%% file: main.tex
\documentclass[letterpaper]{article} 
\usepackage{aaai2027}  
\usepackage[hyphens]{url}  
\usepackage{graphicx} 
\usepackage{natbib}  
\usepackage{caption} 
\usepackage{algorithm}
\usepackage{algorithmic}

\usepackage{amssymb}
\usepackage{xcolor}
\providecommand{\cmark}{}
\providecommand{\xmark}{}
\renewcommand{\cmark}{\textcolor{green!50!black}{\ding{51}}}
\renewcommand{\xmark}{\textcolor{red!80!black}{\ding{55}}}

\usepackage{newfloat}
\usepackage{listings}
\DeclareCaptionStyle{ruled}{labelfont=normalfont,labelsep=colon,strut=off} 
\floatstyle{ruled}
\newfloat{listing}{tb}{lst}{}
\floatname{listing}{Listing}

\usepackage{booktabs}

\title{BiLCS: Dual-View Cut Learning with Bipartite-aware Local Conductance for Attributed Bipartite Community Search}

\author{
    Dongxuan Ge,
    Longlong Lin\corresponding
}

\affiliations{
    Southwest University, Chongqing, China\\
gdx060218060218@email.swu.edu.cn, longlonglin@swu.edu.cn
}

\usepackage{times}
\usepackage{helvet}
\usepackage{courier}
\usepackage[hyphens]{url}
\usepackage{graphicx}
\usepackage{natbib}
\usepackage{subcaption}
\usepackage{caption}
\usepackage{amsmath,amsfonts,amssymb}
\usepackage{textcomp}
\usepackage{verbatim}
\usepackage{comment}

\usepackage{array}
\usepackage{color}
\usepackage{bbding} 
\usepackage{bm}
\usepackage{multirow}
\usepackage{makecell}
\usepackage{booktabs}
\newcommand{\ourname}{\textit{BiLCS}}

\newcommand{\stitle}[1]{%
  \par\noindent
  \textbf{#1}\enspace
  \ignorespaces
}

\newif\ifincludeappendix
\includeappendixtrue

\begin{document}
\maketitle

\begin{abstract}
Attributed bipartite community search aims to retrieve a cohesive subgraph containing a user-specified query node, while simultaneously preserving attribute similarity and cross-type structural cohesiveness. Existing rule-based methods rely on predefined relevance or cohesiveness criteria, limiting their flexibility across different queries. Learning-based methods improve representation capacity, but most are designed for unipartite graphs and require transforming the original bipartite structure into a unipartite graph, which may weaken cross-type interaction semantics. Moreover, existing methods overlook the importance of assessing how each newly added node affects the structural cohesiveness of the current community, potentially admitting incompatible nodes and degrading the resulting community quality. To address these limitations, we propose \textit{BiLCS}, an offline-online neural framework for attributed bipartite community search. Specifically, in the offline training stage, \textit{BiLCS} first integrates structure-attribute induced higher-order random walks to construct a sparse higher-order affinity graph. Then, it jointly optimizes two complementary differentiable cut objectives: Structure-Attribute Higher-order Normalized Cut promotes affinity compactness on the higher-order graph, while OrigBip preserves structural cohesiveness over the original bipartite incidence matrix. Consequently, the learned representations can be reused across arbitrary queries without repeated neural propagation. In the online search stage, we devise Bipartite-aware Local Conductance (BLC) to evaluate how each newly added node affects the structural cohesiveness of the current community. BLC is combined with query-adaptive affinity relevance, local higher-order affinity, and a conductance-based gating mechanism to support reliable community expansion. Extensive experiments on six attributed bipartite graphs against eleven baselines demonstrate the superior performance of \textit{BiLCS}. 
\end{abstract}

\begin{links}
\link{Code}{https://github.com/swu-graph-lab/BiLCS}
\link{Datasets}{https://github.com/swu-graph-lab/BiLCS}
\end{links}

\input{introduction}

\input{related_work}

\input{problem_formulation}

\input{algorithm}

\input{experiment}

\section{Conclusion}
In this paper, we introduced \ourname, an offline-online neural framework for attributed bipartite community search. \ourname\ constructs a sparse higher-order affinity graph and jointly optimizes SAH-Ncut and OrigBip to preserve affinity compactness and original bipartite cohesiveness. The learned representations are reusable across queries without repeated neural propagation. During expansion, BLC evaluates candidate node effects on community affinity and structure, while a conductance gate prevents unreliable additions. Experiments on six attributed bipartite graphs show that \ourname\ outperforms eleven representative baselines.

\clearpage
\section*{Acknowledgments}
  The work is supported in part by the  National Natural Science Foundation of China under Grant 62402399. Longlong Lin is the corresponding author.

\bibliography{aaai2027}

\ifincludeappendix

    \clearpage
    \appendix
    \setcounter{secnumdepth}{1}

    \setcounter{lemma}{0}
    \renewcommand{\thelemma}{\thesection.\arabic{lemma}}

\input{Supp}

\end{document}

%% file: introduction.tex
\section{Introduction} \label{sec:intro}

Bipartite graphs provide a natural representation for interactions between two distinct types of entities, such as users and items, authors and papers, or diseases and genes~\cite{yang2024tpo,sariyuce2018peeling}. Unlike homogeneous graphs, bipartite graphs contain edges only between nodes of different types, thereby preserving the heterogeneous cross-type interaction patterns inherent in many real-world systems. Their broad applicability has motivated numerous studies on bipartite graph analysis~\cite{wang2024bipartite}. Among various analysis tasks, attributed bipartite community search aims to retrieve a cohesive subgraph containing the user-specified query node, where the returned subgraph is expected to exhibit both dense interaction patterns and similar attribute semantics~\cite{fang2020survey}. This task supports numerous applications, including recommender systems and fraud detection~\cite{wangICDE21,wangperbc,DBLP:journals/tkde/OuLWYL26,LiAWCS22,xu2023attributedbcs,Zhangbitruss,ZHOUSize23,zhang2024size,DBLP:journals/eswa/WangGLW26}.

Existing methods can be broadly categorized into rule-based
and learning-based methods. Rule-based methods identify
target communities using predefined relevance or cohesiveness
criteria~\cite{fang2020survey,abidi2022personalized,
xu2023attributedbcs,ye2023topr,lakhotia2023parallelpeeling,
wang2022distributedbitruss}. Although these criteria are interpretable and can explicitly encode particular structural patterns, the resulting communities are largely determined by handcrafted and fixed rules. Such rigidity makes it difficult to adaptively balance attribute semantics and bipartite structural cohesiveness across different queries, often leading to sub-optimal empirical performance~\cite{ding2026scsah,DBLP:conf/mir/LiuLYOZY025}. To improve modeling flexibility, learning-based methods have recently been 
 introduced and have promising empirical performance~\cite{jiang2022qdgnn,li2023coclep,chen2025communitydf,
lin2025ncsac}.  However, most of these methods are originally designed  for attributed unipartite graphs, where
query-aware representations
are learned through graph neural networks, contrastive
learning, or generative modeling
~\cite{jiang2022qdgnn,li2023coclep,chen2025communitydf,
lin2025ncsac}. When adapted to bipartite graphs, they usually need to transform the original bipartite graph into a unipartite graph before representation learning or community decoding. Although they provide powerful learning-based objectives, such transformations may obscure the distinction between node types and weaken the semantics of cross-type interactions.  Consequently, the learned representations may fail to faithfully preserve the heterogeneous interaction structure that determines structural cohesiveness in the original bipartite graph.
More recently, SCSAH~\cite{ding2026scsah} performs neural community search on attributed heterogeneous information networks by encoding compact multi-view semantic tokens with a view-aware graph Transformer and contrastive learning. Since bipartite graphs constitute a special class of heterogeneous information networks, SCSAH can be applied to this setting.   Nevertheless, it does not explicitly model the original bipartite incidence structure as an independent learning view. Besides, during community expansion, it fails to consider whether adding candidate nodes degrades the structural cohesiveness of the community, even when the overall affinity similarity of the current community is guaranteed.

To address these limitations, we propose \ourname, an offline-online neural attributed bipartite community search framework. 
In the offline stage, \ourname\ first integrates structure-attribute induced higher-order random walks to construct a sparse higher-order affinity graph, directly capturing latent affinity relationships beyond direct bipartite interactions.  We then formulate two complementary differentiable normalized-cut objectives: Structure-Attribute Higher-order Normalized Cut (SAH-Ncut) on the higher-order graph to promote affinity compactness, while OrigBip operates directly on the raw bipartite incidence matrix to preserve original bipartite structural cohesiveness. These objectives jointly optimize a dual-view encoder, enabling the learned representations to capture latent affinity relationships without discarding bipartite-specific interaction patterns. 
 Since this learning process is completed entirely offline, the resulting representations can be reused across arbitrary queries without repeated neural propagation. 
In the online search stage, \ourname\ devises Bipartite-aware Local Conductance (BLC) to evaluate how adding each candidate node affects the overall affinity coherence and structural cohesiveness of the current community. Thus, the score derived from BLC is integrated with query-adaptive affinity relevance and local higher-order affinity to rank candidate additions. To avoid selecting highly affinity-favorable but structurally unreliable expansions, \ourname\ further employs a conductance-based gating mechanism~\cite{andersen2006local,DBLP:conf/aaai/LinLJ23} to select highly ranked candidate nodes whose addition does not significantly degrade the structural cohesiveness of the community\cite{DBLP:conf/www/LinWLDNZ26,DBLP:journals/tbd/LinHCYLJ25}.  In a nutshell, our main contributions are summarized as follows:

\stitle{Cut-Guided Dual-View Offline Learning.}
We construct a sparse higher-order affinity graph by integrating structure-attribute induced random walks, and jointly optimize two complementary differentiable cut objectives. Specifically, SAH-Ncut promotes affinity compactness on the higher-order graph, while OrigBip preserves structural cohesiveness over the original bipartite incidence matrix. Their joint optimization enables \ourname\ to capture latent structure-attribute relationships without losing bipartite-specific interaction patterns, while producing reusable representations for arbitrary queries without repeated neural propagation.

\stitle{BLC-guided Online Community Search.}
We devise BLC to evaluate how adding each candidate affects the overall affinity coherence and structural cohesiveness of the current community. By integrating BLC with query-adaptive affinity relevance and local higher-order affinity, \ourname\ balances candidate relevance with community quality during expansion. A conductance-based gating mechanism further prevents affinity-favorable but structurally unreliable candidates from degrading the resulting community.

\stitle {Comprehensive Experiments.} We conduct extensive experiments on six attributed bipartite graphs against eleven competitor baselines. The results show that \ourname\ achieves superior performance across evaluation metrics, demonstrating the effectiveness of the overall framework.

%% file: related_work.tex
\section{Related Work}
\label{sec:existing}

\stitle{Rule-based bipartite community search methods} retrieve a community containing a user-specified query node according to predefined relevance or cohesiveness criteria~\cite{fang2020survey,abidi2022personalized,xu2023attributedbcs,ye2023topr,lakhotia2023parallelpeeling,wang2022distributedbitruss}. For example, TOP-$r$~\cite{ye2023topr} first ranks candidate
nodes using a predefined bipartite relevance function and
selects top-$r$ nodes as the target community, whereas
$K$-wing~\cite{lakhotia2023parallelpeeling} and
Bitruss~\cite{wang2022distributedbitruss} exploit
wing/truss-style cohesive patterns to identify structurally
dense bipartite communities. Significant
\((\alpha,\beta)\)-community search~\cite{wangICDE21} combines bipartite degree constraints
with edge significance. Attributed
\((\alpha,\beta)\)-community search~\cite{LiAWCS22,
xu2023attributedbcs} integrates attribute relevance with
predefined structural cohesiveness. 
These methods are appealing because their predefined criteria are interpretable and can explicitly reflect the unique heterogeneous interaction patterns underlying bipartite graphs. However, their community quality is largely determined by these predefined and fixed rules, limiting their ability to adaptively capture complex dependencies between node attributes and bipartite topology and often leading to suboptimal empirical performance.

\stitle{Learning-based bipartite community search methods} alleviate the reliance on manually designed rules by learning
query-aware representations and community scoring functions. For example,
ICS-GNN formulates interactive community search as
GNN-based membership prediction over a query-dependent
subgraph~\cite{gao2021icsgnn}. AQD-GNN extends
query-driven graph neural community search to attributed
graphs~\cite{jiang2022qdgnn}. COCLEP learns community-aware
representations through contrastive
semi-supervision~\cite{li2023coclep}. NCSAC uses reinforcement learning to extract and refine query-specific communities~\cite{lin2025ncsac}.
ALICE combines adaptive
candidate-subgraph extraction with structure-attribute
consistency learning for large-scale attributed
graphs~\cite{wang2024alice}. CommunityDF further incorporates
generative signals to retrieve query-specific
communities~\cite{chen2025communitydf}. When adapted to bipartite graphs, these methods typically require transforming the original bipartite graph into a unipartite graph. Such transformations may weaken the affinity information conveyed by cross-type interactions, making it difficult to preserve the distinctive heterogeneous interaction structure of bipartite graphs.
More recently, SCSAH supports community search on bipartite graphs by preconstructing multi-view graph semantic features and reusing learned community representations~\cite{ding2026scsah}. Although SCSAH captures cross-type interactions, it does not explicitly model the structural cohesiveness of the final community.

%% file: problem_formulation.tex
\section{Preliminaries}

Let $G=(U,V,E,X)$
be an attributed bipartite graph, where
$U=\{u_1,\ldots,u_n\}$ and
$V=\{v_1,\ldots,v_m\}$ are two disjoint node sets, and
$E\subseteq U\times V$ contains edges only between
the two node sets. In this paper, nodes in $U$ are regarded as
target nodes, while nodes in $V$ provide auxiliary interaction
evidence. Each target node $u_i\in U$ is associated with a
$d$-dimensional attribute vector $x_{u_i}\in\mathbb{R}^{d}$, and all
target-side attributes are stacked row-wise into
\(X \in \mathbb{R}_{\geq 0}^{n \times d}\). Nodes in
$V$ are assumed to have no attributes. We denote the bipartite
adjacency matrix by $A\in\{0,1\}^{n\times m}$, where
$A_{ij}=1$ if $(u_i,v_j)\in E$ and $A_{ij}=0$
otherwise. Throughout this paper, matrix and vector symbols are written
without boldface unless otherwise specified. For a matrix $M$,
$M[i]$ denotes its $i$-th row. We use $\|M\|_F$ and
$\|z\|_2$ to denote the Frobenius norm and the Euclidean norm,
respectively.


Given an attributed bipartite graph $G=(U,V,E,X)$ and a query node $q\in U$, attributed bipartite community search seeks a target-side community $C_q\subseteq U$ that contains $q$ and exhibits both dense interaction patterns and similar attribute semantics. Different from community search on unipartite attributed graphs, nodes on the target side of a bipartite graph are not directly connected. Their structural relatedness must therefore be derived from shared neighbors and alternating paths, such as (\(U\!\rightarrow\!V\!\rightarrow\!U\)). In addition, because node attributes are available only on the target side, the bipartite topology provides essential contextual information for interpreting semantic similarity among target nodes. An effective solution should thus jointly model target-side attributes and native cross-type interactions, while directly assessing community quality in the original bipartite space rather than relying on a separate post-processing procedure.

%% file: algorithm.tex
\begin{figure*}[t]
    \centering
    \includegraphics[width=0.96\linewidth]{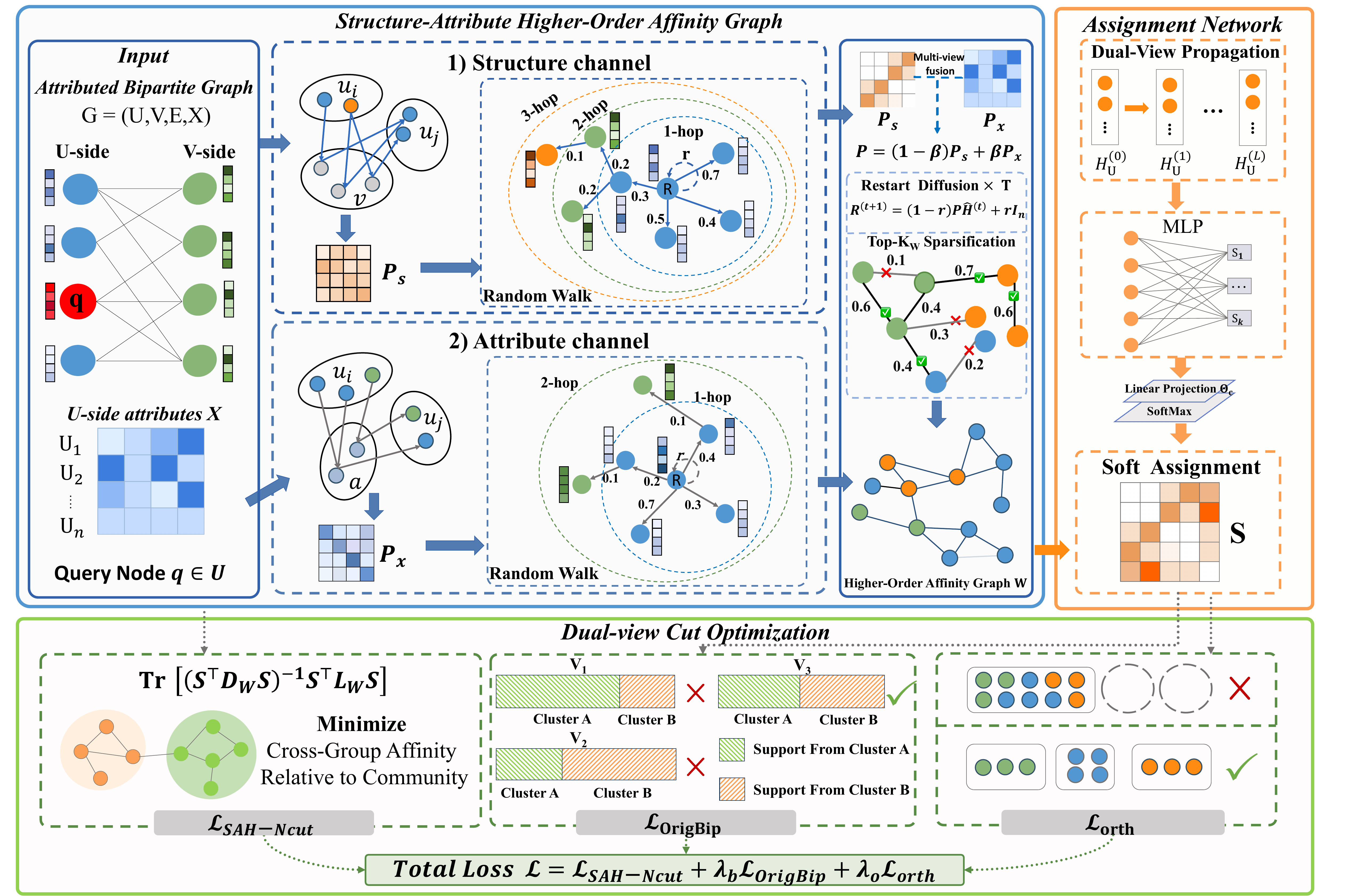}
    \caption{The overview of the offline learning stage in
\ourname. The encoder jointly exploits the original bipartite graph
$A$ and higher-order affinity graph $W$, and is optimized by two
cut-based objectives and a soft-assignment orthogonality regularization.}
    \label{fig:Frame}
\end{figure*}

\section{\ourname: The Proposed Solution} \label{sec:our}
In this section, we present \ourname, an offline-online attributed bipartite community search framework. The offline stage (Figure \ref{fig:Frame}) first constructs a structure-attribute higher-order affinity graph via higher-order random walks. Then, it executes the dual-view cut optimization to learn reusable representations of affinity coherence and original structural cohesiveness. The online stage performs community expansion by integrating affinity relevance with bipartite-aware structural evaluation, followed by conservative screening. 

\subsection{Cut-Guided Dual-View Offline Learning}

\subsubsection{Structure-Attribute Higher-Order Affinity Graph} We construct a sparse higher-order affinity graph through
restart propagation induced by a mixed structure-attribute
random-walk operator.
The degree and mass matrices are
\(D_U=\operatorname{diag}(A\mathbf1_m)\),
\(D_V=\operatorname{diag}(A^\top\mathbf1_n)\),
\(D_X=\operatorname{diag}(X\mathbf1_d)\), and
\(D_F=\operatorname{diag}(X^\top\mathbf1_n)\).
The structural and attribute-induced two-step transition operators are
\begin{equation}
P_s=D_U^{-1}AD_V^{-1}A^\top,\qquad
P_x=D_X^{-1}XD_F^{-1}X^\top.
\label{eq:p_spx}
\end{equation}
Here, \(P_s\) represents normalized
\(U\!\rightarrow\!V\!\rightarrow\!U\) transitions and reduces the
influence of highly connected auxiliary nodes
~\cite{zhou2006hypergraphs}. Analogously, \(P_x\) represents
\(U\!\rightarrow\!\text{attribute}\!\rightarrow\!U\) transitions
and discounts widely shared attributes. For target nodes with positive
structural degree and attribute mass, both operators are
row-stochastic. Their entry-wise interpretations and the corresponding
row-stochasticity analysis are provided in Section B of our full paper.
We fuse the two operators before propagation:
\begin{equation}
P=(1-\beta)P_s+\beta P_x.
\label{eq:fusion}
\end{equation}
The coefficient \(\beta\in[0,1]\) balances structural and
attribute-induced transitions. Performing fusion before diffusion
allows multi-step walks to contain both view-specific transitions and
ordered cross-view compositions. Starting from \(\widehat H^{(0)}=I_n\), we perform \(T\) steps of
restart diffusion over \(P\)~\cite{tong2006fast}. At iteration \(t+1\),
the pre-truncation affinity state is
\begin{equation}
R^{(t+1)}
=
(1-r)P\widehat H^{(t)}+rI_n,
\label{eq:restart_update}
\end{equation}
where \(r\in(0,1)\) is the restart probability. The first term
extends the affinities retained at iteration \(t\) by one mixed-view
transition, while the second term preserves source-specific
information through diagonal restart mass.

Instead of applying sparsification only after the final iteration,
we perform row-wise truncation after every update. For each node \(i\),
\(\Omega_i^{(t+1)}\) denotes the indices of the top-\(k_w\) positive
off-diagonal entries in row \(i\) of \(R^{(t+1)}\). The retained
affinity state is defined as
\begin{equation}
\widehat H_{ij}^{(t+1)}
=
\begin{cases}
R_{ij}^{(t+1)},
& j=i\ \text{or}\ j\in\Omega_i^{(t+1)},\\
0,
& \text{otherwise}.
\end{cases}
\label{eq:restart_pruning}
\end{equation}
At each iteration, only the diagonal entry and the top-\(k_w\)
positive off-diagonal affinities of each node are retained. Subsequent
propagation therefore focuses on the strongest affinity relations
while controlling support growth~\cite{DBLP:journals/tii/ChenLLJ26,DBLP:journals/ieeejas/LinL26}.
The deterministic tie-handling rule and additional implementation
details are provided in Section B of our full paper.

After \(T\) iterations, we remove self-affinities and symmetrize the
retained scores:
\begin{equation}
W=
\frac{1}{2}\left[
\operatorname{off}\!\left(\widehat H^{(T)}\right)
+
\operatorname{off}\!\left(\widehat H^{(T)}\right)^\top
\right],
\label{eq:affinity_graph}
\end{equation}
where \(\operatorname{off}(\cdot)\) sets diagonal entries to zero. \(W\) is a sparse and symmetric structure-attribute higher-order affinity graph.

\subsubsection{Dual-View Cut Optimization}

To learn target representations from the complementary
original-incidence and higher-order-affinity views, we design a dual-view encoder over
\(A\) and \(W\).
Target and auxiliary representations are initialized as $H_U^{(0)}=\operatorname{MLP}_x(X)$ and $H_V^{(0)}=E_V$, where $\operatorname{MLP}_x$ projects target attributes into $\mathbb R^h$ and $E_V\in\mathbb R^{m\times h}$ is trainable, since $V$ lacks attributes. The normalized operators are $\bar A=D_U^{-1/2}AD_V^{-1/2}$ and $\bar W=D_W^{-1/2}WD_W^{-1/2}$, with $D_W=\operatorname{diag}(W\mathbf 1_n)$ and zero-degree inverses set to zero. At each layer $\ell=0,\ldots,L-1$, the incidence branch performs residual $U\!\rightarrow\!V\!\rightarrow\!U$ propagation through $\bar A^\top$ and $\bar A$ with trainable matrices $\Theta_V^{(\ell)},\Theta_U^{(\ell)}\in\mathbb R^{h\times h}$, producing $\widetilde H_U^{(\ell+1)}$. 
The higher-order branch then aggregates affinities over $\bar W$:
\begin{equation}
H_U^{(\ell+1)}
=
\operatorname{ReLU}\left(
\bar W\widetilde H_U^{(\ell+1)}
\Gamma^{(\ell)}
+
\widetilde H_U^{(\ell+1)}
\right),
\label{eq:dual_view_encoder}
\end{equation}
where \(\Gamma^{(\ell)}\in\mathbb R^{h\times h}\) is trainable, and the
residual term retains the incidence-view representation so neither
overwrites the other.
After \(L\) propagation layers, the target representation is
\(Z=H_U^{(L)}\). A row-wise assignment head produces
\begin{equation}
S
=
\operatorname{softmax}_{\mathrm{row}}(Z\Theta_c)
\in\mathbb R^{n\times K},
\qquad
\Theta_c\in\mathbb R^{h\times K}.
\label{eq:latent_assignment}
\end{equation}
Each row of \(S\) is a soft distribution over \(K\ll n\) latent groups,
on which three objectives are imposed. Detailed updates appear in Section C of our full paper.  
The encoder and
assignment head are jointly optimized by three objectives.

\noindent\textbf{(1) Cut-Based Affinity Loss.}
Since \(W\) integrates structural and attribute affinities, the
assignment should preserve strong affinities within groups while
penalizing affinities across group boundaries. Following differentiable
cut-based clustering~\cite{bianchi2020spectral}, with
\(L_W=D_W-W\), we define
\begin{equation}
\mathcal L_{\mathrm{SAH\text{-}Ncut}}
=
\frac{1}{K}
\operatorname{Tr}\!\left[
\left(S^\top D_WS\right)^{-1}S^\top L_WS
\right].
\label{eq:sah_loss}
\end{equation}
Here, \(S^\top L_WS\) measures assignment
disagreement across affinity edges, while \(S^\top D_WS\) provides
the corresponding volume normalization. Minimizing this loss thus
encourages cohesive, volume-normalized groups on \(W\).

\noindent\textbf{(2) Original Bipartite Loss.} 
SAH-Ncut operates on \(W\) but does not explicitly constrain how each
auxiliary node distributes its interaction support across groups. We
therefore evaluate the assignments directly on the original incidence
matrix \(A\). With $M=A^\top S$, $M_{vk}$ denotes the incidence mass assigned to group $k$ through auxiliary node $v$, and $d_v=\sum_{u\in U}A_{uv}$. We further set
\(\omega_v=\frac{1}{\log_2(2+d_v)}\) to downweight high-degree auxiliary nodes:
\begin{equation}
\mathcal L_{\mathrm{OrigBip}}
=
\frac{1}{K}
\sum_{k=1}^{K}
\frac{
\sum_{v\in V}\omega_vM_{vk}(d_v-M_{vk})
}{
\sum_{v\in V}\omega_vd_vM_{vk}
}.
\label{eq:orig_bip_loss}
\end{equation}
The numerator penalizes interaction support dispersed across groups, while the denominator provides weighted volume normalization. Minimizing OrigBip encourages cohesive assignments in the original bipartite structure.

\noindent\textbf{(3) Orthogonality Regularization Loss.} To discourage overlapping assignments and collapse into only a few
groups, we add the following orthogonality regularizer:
\begin{equation}
\mathcal L_{\mathrm{orth}}
=
\left\|
\frac{S^\top S}{\|S^\top S\|_F}
-
\frac{I_K}{\sqrt K}
\right\|_F^2.
\label{eq:orth_loss}
\end{equation}

Following the above analysis, the final offline objective is
\begin{equation}
\mathcal L
=
\mathcal L_{\mathrm{SAH\text{-}Ncut}}
+
\lambda_b\mathcal L_{\mathrm{OrigBip}}
+
\lambda_0\mathcal L_{\mathrm{orth}},
\label{eq:offline_objective}
\end{equation}
where \(\lambda_b,\lambda_0>0\) weight the original-incidence
and orthogonality terms. 
The encoder and assignment head are trained under the joint objective with gradient-based optimization.

\subsection{BLC-Guided Online Community Search}
\label{subsec:online_search}

Building on the representations learned by the dual-view cut
optimization, online search expands a community without
additional neural propagation. Given a query node \(q\in U\)
and a target-size budget \(k_c\), the search initializes
\(C=\{q\}\) and progressively adds candidate nodes recalled from the
original incidence structure and the learned representations.

Expansion is guided by BLC, which evaluates the current community
\(C\subseteq U\) from both views. Writing \(\bar C=U\setminus C\), and
letting \(\operatorname{cut}_W(C,\bar C)=\sum_{i\in C}\sum_{j\in\bar
C}W_{ij}\) and \(\operatorname{vol}_W(C)=\sum_{i\in C}\sum_{j\in
U}W_{ij}\) be the cut and volume on the symmetric nonnegative affinity
graph \(W\), the higher-order view is measured by the conductance
\begin{equation}
\phi_W(C)
=
\frac{
\operatorname{cut}_W(C,\bar C)
}{
\min\{
\operatorname{vol}_W(C),
\operatorname{vol}_W(\bar C)
\}
}.
\label{eq:target_conductance}
\end{equation}
The original-incidence view is evaluated directly from \(A\) through the
incidence counts \(m_v(C)=\sum_{u\in C}A_{uv}\) of the auxiliary nodes
\(v\in V\):
\begin{equation}
\psi_A(C)
=
\frac{
\sum_{v\in V}
\omega_vm_v(C)\bigl(d_v-m_v(C)\bigr)
}{
\sum_{v\in V}
\omega_vd_vm_v(C)
}.
\label{eq:orig_bip_eval}
\end{equation}
BLC combines the two complementary evaluations:
\begin{equation}
\operatorname{BLC}(C)
=
\eta_s\phi_W(C)
+
(1-\eta_s)\psi_A(C),
\label{eq:blc}
\end{equation}
where \(\eta_s\in[0,1]\) controls their relative contributions. Both
components lie in \([0,1]\) and are smaller for more cohesive
communities, hence so is BLC(C). Under a hard
assignment, \(\psi_A\) exactly recovers the group-wise OrigBip ratio and
\(\phi_W\) is the symmetric-conductance counterpart of the group-wise
SAH-Ncut term, so the online criterion is aligned with the offline
objectives. 

Expansion proceeds within the candidate frontier
\(\mathcal F(C)=\mathcal B_A(C)\cup
\operatorname{Top}_{m_z}(U\setminus C;r_Z)\),
where \(\mathcal B_A(C)=\{u\in U\setminus C:
\exists\,u'\in C,v\in V,\ A_{uv}A_{u'v}>0\}\) collects the nodes sharing
at least one \(V\)-side neighbor with \(C\), and
\(\operatorname{Top}_{m_z}(U\setminus C;r_Z)\) keeps the \(m_z\) nodes of
largest \(r_Z(u,C)=\max_{u'\in C}\operatorname{sim}(Z_u,Z_{u'})\), with
\(\operatorname{sim}\) the cosine similarity. The first branch preserves
connectivity, while the second recalls nodes that agree with \(C\)
semantically despite missing incidences.

Given the frontier, \(Z\) drives recall whereas the compact soft
assignment \(S\) drives ranking. We form the query-conditioned prototype
\(g(C,q)=\rho S_q+(1-\rho)|C|^{-1}\sum_{u'\in C}S_{u'}\),
where \(\rho\in[0,1]\) anchors the search to \(q\) and controls drift
toward the growing community, and measure local higher-order affinity by
\(\operatorname{loc}_W(u,C)=\max_{u'\in C}W_{uu'}\)
and structural cost by
\(\Delta_{\mathrm{BLC}}(u\mid C)=\operatorname{BLC}(C\cup\{u\})-\operatorname{BLC}(C)\).
Each candidate \(u\in\mathcal F(C)\) is then scored as
\begin{equation}
\begin{aligned}
\operatorname{score}(q,u\mid C)
=\;&
\operatorname{sim}(S_u,g(C,q))
+
\operatorname{loc}_W(u,C)\\
&-
\Delta_{\mathrm{BLC}}(u\mid C).
\end{aligned}
\label{eq:online_score}
\end{equation}

To prevent highly ranked candidates from substantially degrading
original-incidence cohesiveness, a structural screen follows the
ranking: candidates are examined in descending score order, and \(u\) is
accepted only if
\begin{equation}
\psi_A(C\cup\{u\})
\leq
\psi_A(C)+\delta_0
\label{eq:origbip_gate}
\end{equation}
holds, where \(\delta_0\geq0\) controls the admissible one-step increase
in the original-incidence score. Once a candidate is accepted, the
community, the frontier, the prototype \(g(C,q)\), and the local
statistics are updated incrementally. The search terminates when
\(|C|=k_c\), the frontier is empty, or no candidate passes the screen.

With all offline quantities precomputed, a single query scores and sorts at most \(N\) candidates in each of at most \(k_c-1\) expansion rounds, yielding an online time complexity of \(O\!\left(k_c N\left(K+\log N\right)\right)\). The detailed derivation is provided in Section F of our full paper.

%% file: experiment.tex
\section{Experimental Evaluation}\label{sec:experiments}

\newcommand{\meanstd}[2]{%
  \makecell[c]{#1{\scriptsize$\pm #2$}}%
}

\newcommand{\secondmeanstd}[2]{%
  \makecell[c]{\underline{#1{\scriptsize$\pm #2$}}}%
}

\newcommand{\bestmeanstd}[2]{%
  \makecell[c]{\textbf{#1{\scriptsize$\pm #2$}}}%
}

\begin{table}[t]
\centering
\resizebox{0.9\columnwidth}{!}{%
\begin{tabular}{c|c|c|c|c|c}
\toprule
\textbf{Dataset}
& $\boldsymbol{|U|}$
& $\boldsymbol{|V|}$
& $\boldsymbol{|E|}$
& $\boldsymbol{|d|}$
& $\boldsymbol{|\mathcal{C}|}$ \\
\midrule
Cora      & 1.3K  & 0.8K   & 2.3K  & 1.4K  & 7  \\
CiteSeer  & 1.2K  & 0.7K   & 1.6K  & 3.7K  & 6  \\
Flickr    & 3.7K  & 3.2K   & 93.0K & 12.0K & 9  \\
Google    & 64.5K & 868.9K & 1.4M  & 1.0K  & 5  \\
MovieLens & 6.0K  & 3.8K   & 1.0M  & 0.03K & 21 \\
Marvel    & 6.4K  & 12.6K  & 94.5K & 0.03K & 27 \\
\bottomrule
\end{tabular}
}
\caption{Statistics of datasets. $\boldsymbol{|d|}$ is the target-side attribute dimension and
$\boldsymbol{|\mathcal{C}|}$ is the number of ground-truth communities (\(K = 10^{3},\, M = 10^{6}\)).
}
\label{tab:dataset-statistics}
\end{table}

\begin{table*}[t]
  \centering
  \setlength{\tabcolsep}{3pt}
  \resizebox{\textwidth}{!}{%
    \begin{tabular}{@{}l*{13}{c}@{}}
      \toprule
      \multirow{2}{*}{\makecell[c]{\textbf{Dataset}}} &
      \multirow{2}{*}{\makecell[c]{\textbf{Metric}}} &
      \multicolumn{11}{c}{\textbf{Baselines}} &
      \textbf{Ours} \\
      \cmidrule(r){3-13}
      \cmidrule(r){14-14}
      & &
      \makecell[c]{\textbf{TOP-r}} &
      \makecell[c]{\textbf{K-wing}} &
      \makecell[c]{\textbf{Bitruss}} &
      \makecell[c]{\textbf{AQD-GNN}} &
      \makecell[c]{\textbf{COCLEP}} &
      \makecell[c]{\textbf{CommunityDF}} &
      \makecell[c]{\textbf{NCSAC}} &
      \makecell[c]{\textbf{SCSAH}} &
      \makecell[c]{\textbf{DeepCC}} &
      \makecell[c]{\textbf{TPO}} &
      \makecell[c]{\textbf{HOPE+}} &
      \makecell[c]{\textbf{\ourname}} \\
      \midrule

      \multirow{3}{*}{\makecell[c]{\textbf{Cora}}}
        & F1  & \meanstd{10.31}{0.76} & \meanstd{15.20}{0.98} & \meanstd{9.78}{0.67} & \meanstd{12.11}{0.85} & \meanstd{39.54}{1.39} & \meanstd{43.92}{1.16} & \meanstd{47.92}{0.72} & \meanstd{52.32}{0.70} & \meanstd{19.12}{1.02} & \meanstd{39.66}{1.22} & \secondmeanstd{53.00}{0.77} & \bestmeanstd{54.41}{0.62} \\
        & NMI & \meanstd{9.75}{0.66} & \meanstd{14.38}{0.87} & \meanstd{10.30}{0.64} & \meanstd{7.55}{0.57} & \meanstd{17.71}{0.99} & \secondmeanstd{37.12}{0.87} & \meanstd{36.99}{0.48} & \meanstd{33.00}{0.73} & \meanstd{11.84}{0.78} & \meanstd{30.29}{0.92} & \meanstd{35.18}{0.65} & \bestmeanstd{38.98}{0.55} \\
        & JAC & \meanstd{5.44}{0.58} & \meanstd{8.20}{0.68} & \meanstd{5.02}{0.42} & \meanstd{6.40}{0.48} & \meanstd{24.64}{1.02} & \meanstd{28.13}{1.00} & \meanstd{31.13}{2.86} & \meanstd{35.44}{0.81} & \meanstd{10.50}{0.75} & \meanstd{24.73}{0.80} & \secondmeanstd{36.00}{0.66} & \bestmeanstd{40.95}{0.58} \\
      \midrule

      \multirow{3}{*}{\makecell[c]{\textbf{Flickr}}}
        & F1  & \meanstd{12.90}{0.73} & \meanstd{21.01}{1.02} & \meanstd{11.64}{0.63} & \meanstd{25.73}{1.17} & \meanstd{27.64}{1.07} & \meanstd{35.46}{1.02} & \meanstd{36.92}{1.18} & \bestmeanstd{41.29}{0.72} & \meanstd{13.00}{0.75} & \meanstd{35.77}{0.92} & \meanstd{34.23}{0.80} & \secondmeanstd{39.04}{0.68} \\
        & NMI & \meanstd{9.82}{0.66} & \meanstd{16.53}{0.82} & \meanstd{10.10}{0.53} & \meanstd{12.73}{0.73} & \meanstd{26.31}{0.94} & \meanstd{30.10}{0.82} & \meanstd{29.24}{0.57} & \meanstd{29.86}{0.60} & \meanstd{7.12}{0.49} & \meanstd{28.45}{0.80} & \secondmeanstd{30.72}{0.66} & \bestmeanstd{32.91}{0.54} \\
        & JAC & \meanstd{6.95}{0.43} & \meanstd{11.75}{0.66} & \meanstd{6.14}{0.46} & \meanstd{14.74}{0.79} & \meanstd{16.01}{0.76} & \meanstd{21.71}{0.89} & \meanstd{22.36}{1.37} & \secondmeanstd{25.91}{0.63} & \meanstd{6.95}{0.41} & \meanstd{21.79}{0.77} & \meanstd{20.61}{0.67} & \bestmeanstd{27.62}{0.57} \\
      \midrule

      \multirow{3}{*}{\makecell[c]{\textbf{CiteSeer}}}
        & F1  & \meanstd{15.53}{0.98} & \meanstd{23.50}{1.19} & \meanstd{17.20}{0.85} & \meanstd{28.13}{1.24} & \meanstd{38.25}{1.18} & \meanstd{31.29}{1.00} & \meanstd{37.22}{1.89} & \meanstd{41.39}{0.79} & \meanstd{21.23}{1.07} & \meanstd{41.18}{0.96} & \secondmeanstd{42.07}{0.76} & \bestmeanstd{43.19}{0.63} \\
        & NMI & \meanstd{13.34}{0.76} & \meanstd{20.97}{0.95} & \meanstd{13.62}{0.78} & \meanstd{20.80}{1.09} & \meanstd{33.02}{0.92} & \meanstd{28.54}{0.97} & \meanstd{31.49}{2.70} & \meanstd{32.81}{0.75} & \meanstd{11.56}{0.72} & \secondmeanstd{35.93}{0.83} & \meanstd{34.12}{0.65} & \bestmeanstd{37.51}{0.65} \\
        & JAC & \meanstd{8.41}{0.51} & \meanstd{13.35}{0.74} & \meanstd{9.40}{0.58} & \meanstd{16.39}{0.86} & \meanstd{23.67}{0.84} & \meanstd{18.48}{0.77} & \meanstd{21.49}{0.52} & \meanstd{26.18}{0.67} & \meanstd{11.73}{0.68} & \meanstd{25.81}{0.75} & \secondmeanstd{26.51}{0.63} & \bestmeanstd{30.55}{0.51} \\
      \midrule

      \multirow{3}{*}{\makecell[c]{\textbf{MovieLens}}}
        & F1  & \meanstd{19.73}{0.97} & \meanstd{12.55}{0.79} & \meanstd{11.30}{0.61} & \meanstd{23.39}{1.06} & \meanstd{31.93}{0.96} & \secondmeanstd{31.97}{0.99} & \meanstd{30.28}{0.01} & \meanstd{26.91}{0.84} & \meanstd{10.33}{0.65} & \meanstd{31.20}{0.96} & \meanstd{29.79}{0.85} & \bestmeanstd{33.58}{1.28} \\
        & NMI & \meanstd{14.20}{0.73} & \meanstd{8.86}{0.57} & \meanstd{9.26}{0.56} & \meanstd{16.34}{0.87} & \meanstd{25.71}{0.81} & \meanstd{26.87}{0.89} & \meanstd{26.01}{0.91} & \meanstd{24.35}{0.78} & \meanstd{5.53}{0.42} & \secondmeanstd{27.48}{0.78} & \meanstd{27.20}{0.77} & \bestmeanstd{28.96}{0.74} \\
        & JAC & \meanstd{10.90}{0.63} & \meanstd{6.70}{0.46} & \meanstd{6.05}{0.41} & \meanstd{13.24}{0.72} & \meanstd{19.09}{0.78} & \meanstd{19.11}{0.78} & \bestmeanstd{20.29}{0.14} & \meanstd{15.51}{0.60} & \meanstd{5.47}{0.38} & \meanstd{18.59}{0.71} & \meanstd{17.50}{0.60} & \bestmeanstd{20.84}{0.53} \\
      \midrule

      \multirow{3}{*}{\makecell[c]{\textbf{Google}}}
        & F1  & \meanstd{18.25}{0.88} & \meanstd{22.73}{0.97} & \meanstd{20.12}{0.72} & \multirow{3}{*}{\makecell[c]{OOM}} & \meanstd{39.71}{1.08} & \meanstd{36.21}{1.08} & \meanstd{47.25}{1.63} & \secondmeanstd{51.20}{0.77} & \meanstd{41.26}{1.18} & \multirow{3}{*}{\makecell[c]{OOM}} & \meanstd{47.86}{0.75} & \bestmeanstd{52.52}{0.67} \\
        & NMI & \meanstd{10.28}{0.59} & \meanstd{28.75}{0.91} & \meanstd{18.36}{0.74} & & \meanstd{37.14}{0.99} & \meanstd{32.92}{0.85} & \meanstd{38.99}{0.58} & \secondmeanstd{48.28}{0.68} & \meanstd{29.36}{0.97} & & \meanstd{45.24}{0.79} & \bestmeanstd{48.38}{0.59} \\
        & JAC & \meanstd{10.04}{0.53} & \meanstd{12.86}{0.60} & \meanstd{11.16}{0.55} & & \meanstd{24.77}{0.86} & \meanstd{22.11}{0.76} & \meanstd{29.58}{1.84} & \secondmeanstd{34.42}{0.51} & \meanstd{25.91}{0.85} & & \meanstd{31.42}{0.68} & \bestmeanstd{37.85}{0.54} \\
      \midrule

      \multirow{3}{*}{\makecell[c]{\textbf{Marvel}}}
        & F1  & \meanstd{21.27}{0.89} & \meanstd{13.61}{0.73} & \meanstd{18.64}{0.78} & \meanstd{28.11}{1.04} & \meanstd{40.14}{0.91} & \meanstd{39.13}{0.95} & \meanstd{40.27}{1.82} & \secondmeanstd{43.94}{0.65} & \meanstd{30.17}{0.94} & \meanstd{39.71}{0.87} & \meanstd{43.25}{0.79} & \bestmeanstd{44.78}{0.64} \\
        & NMI & \meanstd{21.18}{0.81} & \meanstd{18.23}{0.79} & \meanstd{18.89}{0.73} & \meanstd{29.19}{0.99} & \meanstd{38.13}{0.80} & \meanstd{38.10}{0.89} & \meanstd{39.19}{1.42} & \meanstd{40.16}{0.63} & \meanstd{21.84}{0.89} & \bestmeanstd{41.98}{0.76} & \meanstd{40.17}{0.67} & \secondmeanstd{40.88}{0.64} \\
        & JAC & \meanstd{11.82}{0.69} & \meanstd{7.33}{0.45} & \meanstd{10.26}{0.56} & \meanstd{16.45}{0.71} & \meanstd{25.12}{0.74} & \meanstd{24.39}{0.72} & \meanstd{26.32}{1.24} & \secondmeanstd{28.17}{0.57} & \meanstd{17.79}{0.74} & \meanstd{24.40}{0.64} & \meanstd{27.55}{0.50} & \bestmeanstd{31.84}{0.55} \\
      \midrule

      \multicolumn{2}{c}{\textbf{Avg.\ Rank}}
        & 10.4
        & 9.4
        & 10.7
        & 9.3
        & 5.7
        & 5.3
        & 4.3
        & 3.6
        & 9.3
        & 5.6
        & \underline{3.4}
        & \textbf{1.1} \\
      \bottomrule
    \end{tabular}%
  }
  \caption{Performance comparison with baselines (\%). ``OOM'' denotes out-of-memory on the GPU. The best and second-best results are highlighted in \textbf{bold} and \underline{underline}, respectively. The last row reports the average rank over all dataset-metric pairs.}
  \label{table:main-result}
\end{table*}

\begin{figure*}[t]
    \centering
    \includegraphics[width=1\linewidth]{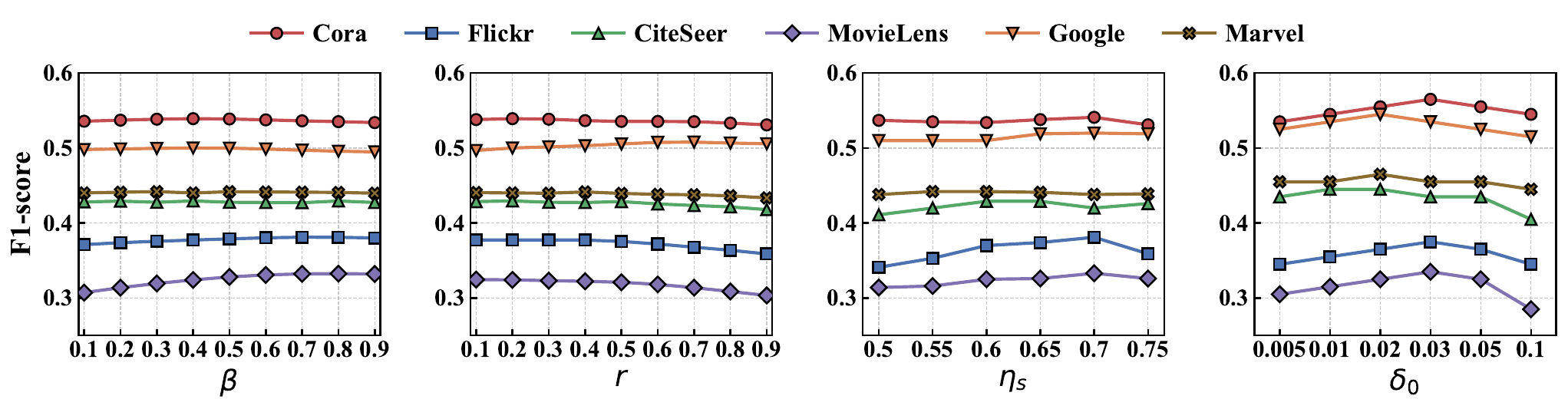}
    \caption{Hyperparameter sensitivity of  the proposed \ourname\ when varying $\beta$, $r$, $\eta_s$, and $\delta_0$.}
    \label{fig:Hyperparameter}
\end{figure*}

\begin{figure*}[t]
    \centering
    \includegraphics[width=1\textwidth]{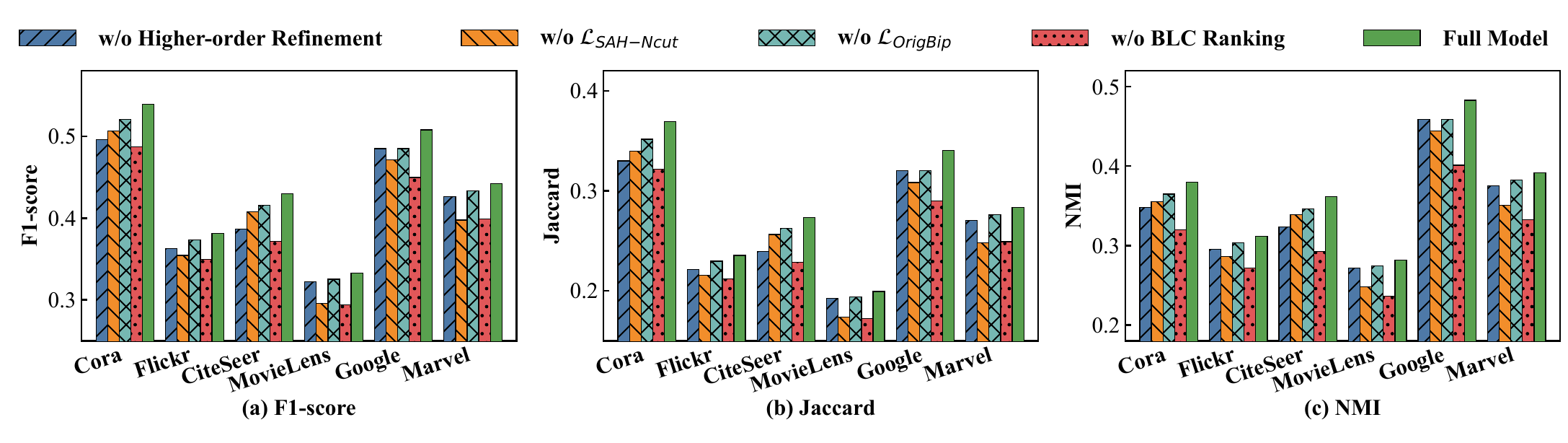}
    \caption{Ablation study of different components evaluated by F1, Jaccard, and NMI metrics (Best viewed in color)}
    \label{fig:ablation_f1}
\end{figure*}

\subsection{Experimental Setup}

\stitle{Datasets.}
We evaluate our proposed \ourname\ on six real-world attributed bipartite graphs \cite{lin2025ncsac,xu2019deepcc,yang2024hopeplus,ye2023topr,lakhotia2023parallelpeeling,wang2022distributedbitruss},
including Cora, CiteSeer, Flickr, MovieLens, Google, and Marvel, with their
statistics reported in Table~\ref{tab:dataset-statistics}. Their detailed descriptions are placed in Section G of our full paper. 

\stitle{Baselines.} The following eleven baselines are implemented for comparison (details in Related Work): (1) Rule-based bipartite community search  methods, including TOP-r~\cite{ye2023topr},
K-wing~\cite{lakhotia2023parallelpeeling}, and
Bitruss~\cite{wang2022distributedbitruss}. (2) Learning-based bipartite community search  methods, including
AQD-GNN~\cite{jiang2022qdgnn}, COCLEP~\cite{li2023coclep}, CommunityDF~\cite{chen2025communitydf}, NCSAC~\cite{lin2025ncsac}, and SCSAH~\cite{ding2026scsah}. (3)
Attributed bipartite graph clustering methods, including
TPO~\cite{yang2024tpo}, DeepCC~\cite{xu2019deepcc}, and
HOPE+~\cite{yang2024hopeplus}.  TPO, DeepCC, and HOPE+ are originally designed for bipartite community detection, which partitions the entire graph into several communities. Following \cite{ding2026scsah,DBLP:journals/pvldb/LinYLZQJJ24}, we adapt them to the query-based setting by first obtaining a global partition using their methods and then returning the community containing the query node. 
All algorithms are conducted on a Linux server equipped with an Intel Xeon(R) Silver 4210 CPU (@2.20GHz), 1 TB RAM, and an NVIDIA RTX A4000 GPU with 16 GB memory.  

\stitle{Metrics.}  We evaluate the community quality using the following metrics: F1-score (F1), Jaccard Similarity (JAC), and Normalized Mutual Information (NMI)~\cite{wang2024scalable,chen2025communitydf}. The larger the value, the better the performance.  Unless specified otherwise, all reported results are means $\pm$ standard deviation over five independent runs.

\stitle{Parameters.} For a fair comparison, each baseline is evaluated using its publicly released configuration or, whenever possible, the parameter setting recommended by the original authors. When no dataset-specific setup is provided, we tune the model over the search space reported in the corresponding study and present its best performance. 
For \ourname, we set the hidden dimension to
$64$ and optimize the model in full batch with a
learning rate of $1\times10^{-3}$ and a weight decay of
$10^{-4}$. 
Unless otherwise specified, we set the structure–attribute balance parameter $\beta=0.2$ and the restart probability  $r=0.2$ for higher-order graph construction. During offline training, the offline loss weights are set to $\lambda_b=0.4$ and $\lambda_o=0.7$. For online search, we use $\eta_s=0.7$ and $\delta_0=0.03$.

\subsection{Performance Comparison with Baselines}
\label{exp:performance}
As shown in Table~\ref{table:main-result}, we make the following observations:
(1) \ourname\ improves F1, NMI, and JAC by $4.1\%$, $7.0\%$, and $10.22\%$, respectively, compared with the strongest baseline on average. Moreover, \ourname\ achieves an Avg.~Rank of $1.3$, substantially outperforming the runner-up baseline method. (2) Compared with the latest baseline SCSAH, which directly models heterogeneous interactions in bipartite graphs, \ourname\ reduces the Avg.~Rank from $3.4$ to $1.1$. This improvement further highlights the importance of explicitly accounting for the structural cohesiveness of the resulting community. The non-leading results mainly occur on Flickr containing highly connected auxiliary nodes. Since these auxiliary nodes are connected to many target-side nodes, adding an individual candidate may cause only a small structural change, making candidate distinction more difficult during community expansion.
(3) On Google, AQD-GNN and TPO suffer out-of-memory (OOM) errors, whereas \ourname\ runs successfully with the best results across all three metrics. This demonstrates its practical applicability under demanding memory constraints and confirms that \ourname\ identifies higher-quality communities, aligning with our theoretical analysis.

\subsection{{Hyperparameter Analysis}}
Figure~\ref{fig:Hyperparameter} illustrates the hyperparameter sensitivity of the proposed \ourname\ when varying $\beta$, $r$, $\eta_s$, and $\delta_0$. As can be seen, (1) The mixing coefficient $\beta$ controls the relative
contributions of structural and attribute transitions in constructing
the higher-order affinity graph. The performance remains stable over
a broad range of $\beta$ on most datasets. This indicates that
\ourname\ is generally robust to the structure-attribute mixture,
although their relative importance varies across datasets. (2) Increasing
the restart probability $r$, in contrast, degrades performance on most
datasets, particularly at large values. Frequent restarts restrict the
effective propagation range and consequently weaken the higher-order
dependencies captured by the affinity graph. (3) For online community expansion, $\eta_s$ balances affinity-graph
conductance and structural cohesiveness in the original bipartite
incidence view. All six datasets achieve their best or near-best performance when
$\eta_s$ lies between $0.60$ and $0.70$, indicating that moderately
emphasizing affinity conductance while preserving structural
cohesiveness in the original bipartite graph provides an effective
balance across datasets. (4) The tolerance
$\delta_0$ controls the admissible degradation of original-view
conductance during candidate expansion. The best results consistently
occur at $0.02$ or $0.03$: an overly small value rejects beneficial
expansions, whereas an overly large value admits candidates that
substantially weaken structural cohesiveness.
These experiments suggest that  $\beta$ admits
a broad effective range, $\eta_s$ and $\delta_0$ exhibit
consistent operating intervals across datasets, and excessively large
$r$ or $\delta_0$ should be avoided.

\subsection{Ablation Studies}
Figure~\ref{fig:ablation_f1} presents the ablation results for four
key components of \ourname. Specifically, w/o Higher-order
Refinement removes the higher-order refinement module. w/o
$\mathcal{L}_{\mathrm{SAH\text{-}Ncut}}$ and w/o
$\mathcal{L}_{\mathrm{OrigBip}}$ denote the variants trained without
the higher-order affinity loss and the original bipartite structure
loss, respectively. w/o BLC Ranking removes BLC from candidate
ranking during online community expansion. As can be seen,  we make the following observations.
(1) \ourname \ (i.e., Full Model) vs. w/o Higher-order Refinement. Removing the
higher-order refinement module results in an average relative
performance drop of $6.32\%$. This confirms that propagating
higher-order structural and attribute information helps identify
nodes belonging to the target community.
(2) \ourname \ vs. w/o
$\mathcal{L}_{\mathrm{SAH\text{-}Ncut}}$ and w/o
$\mathcal{L}_{\mathrm{OrigBip}}$. Removing
$\mathcal{L}_{\mathrm{SAH\text{-}Ncut}}$ causes an average relative
drop of $8.62\%$, showing that this objective guides the model to
learn communities with strong cohesiveness in the higher-order
affinity graph. Removing $\mathcal{L}_{\mathrm{OrigBip}}$ also
consistently reduces performance, indicating that the original
bipartite connections provide structural information that cannot
be fully captured by the aggregated affinity graph.
(3) \ourname\ vs. w/o BLC Ranking. Removing BLC Ranking produces
the largest performance decline on most datasets across the three
metrics. This demonstrates that considering how the overall
community cohesiveness changes after adding each candidate improves
online community expansion. Overall, the results verify the
effectiveness of higher-order refinement, the training
objectives, and BLC-guided candidate ranking.

\subsection{Other Experiments}
Due to space limitations, we report the efficiency evaluation, scalability testing, case study, complete hyperparameter sensitivity analysis, and comparison with traditional Ncut in Section H of our full paper.

%% file: Supp.tex
\section{Technical Supplement Content}

The Technical Supplement is organized as follows:
\begin{itemize}
    \item \textbf{Section~\ref{app:structure_attribute_affinity} Structure-attribute affinity construction.}
    Transition semantics, ordered mixed-view paths, stepwise sparse
    diffusion, and the complete affinity-construction algorithm.
    \item \textbf{Section~\ref{app:dual_view_encoder}
    Dual-view encoder recurrence.}
    Complete layer-wise updates, propagation order, residual paths, and
    normalization used by the offline encoder.
    \item \textbf{Section~\ref{app:sah_derivation} Cut-objective derivations.}
    Discrete definitions, soft relaxations, and theoretical properties
    of SAH-Ncut and OrigBip.
    \item \textbf{Section~\ref{app:BLC} Offline-online correspondence.}
    The relationship between the offline cut objectives and the two
    cohesiveness components used by online BLC.
    \item \textbf{Section~\ref{app:online_complexity} Complete procedures and complexity.}
    Pseudocode for offline learning and online community search,
    together with the per-query complexity analysis.
    \item \textbf{Section~\ref{app:setup} Detailed experimental setup.}
    The comparison of SOTA methods, datasets, baseline adaptations, evaluation metrics, hardware, and
    dataset-specific hyperparameter configurations.
    \item \textbf{Section~\ref{app:ADD} Additional experimental evaluation.}
    Efficiency, comparison with Traditional Ncut, hyperparameter
    sensitivity, case study, scalability, additional ablation studies, and truncation-schedule
    analyses.
\end{itemize}

\section{Structure-Attribute Affinity Construction}
\label{app:structure_attribute_affinity}
Algorithm~\ref{alg:mixed_view_affinity} summarizes the complete
construction of the structure-attribute higher-order affinity graph, which mainly consists of the following three components.

\subsection{Transition Semantics}
The analysis assumes that \(A\) and \(X\) are nonnegative and that
every retained target node has positive structural degree and attribute
mass. Inverse entries associated with zero-degree auxiliary nodes or
zero-mass attribute dimensions are set to zero; the corresponding
columns make no contribution to the transition operators.

The structural and attribute-induced two-step transition operators
have the following entry-wise forms:
\begin{equation}
\begin{aligned}
(P_s)_{ij}
&=
\sum_{v\in V}
\frac{A_{iv}A_{jv}}
{(D_U)_{ii}(D_V)_{vv}},\\
(P_x)_{ij}
&=
\sum_{f=1}^{d}
\frac{X_{if}X_{jf}}
{(D_X)_{ii}(D_F)_{ff}}.
\end{aligned}
\label{eq:app_transition_entries}
\end{equation}
The first expression aggregates normalized
\(U\!\rightarrow\!V\!\rightarrow\!U\) transitions through shared
auxiliary nodes, with high-degree auxiliary nodes receiving smaller
contributions. Analogously, the second aggregates
\(U\!\rightarrow\!\text{attribute}\!\rightarrow\!U\) transitions and
discounts widely shared attributes.

\begin{algorithm}[t]\small
  \caption{\small Higher-Order Random-Walk Affinity Construction}
  \label{alg:mixed_view_affinity}
  \begin{algorithmic}[1]
    \REQUIRE \small Incidence matrix \(A\), target-side attribute
matrix \(X\)
    \ENSURE \small Symmetric higher-order affinity graph \(W\)
    \STATE Compute \(D_U,D_V,D_X,D_F\) from \(A\) and \(X\)
    \STATE \(P_s\gets D_U^{-1}AD_V^{-1}A^\top\),
    \(P_x\gets D_X^{-1}XD_F^{-1}X^\top\)
    \STATE \(P\gets(1-\beta)P_s+\beta P_x\);
    \(\widehat H^{(0)}\gets I_n\)
    \FOR{\(t=0,\ldots,T-1\)}
    \STATE \(R^{(t+1)}\gets
    (1-r)P\widehat H^{(t)}+rI_n\)
    \FOR{\(i=1,\ldots,n\)}
    \STATE \(\Omega_i^{(t+1)}\gets
      \operatorname{TOPK}^{+}_{k_w}
    (R_{i,U\setminus\{i\}}^{(t+1)})\)
    \STATE \(\widehat H_{i,:}^{(t+1)}
    \gets\mathbf 0^\top\)
    \STATE \(\widehat H_{i,j}^{(t+1)}
    \gets R_{ij}^{(t+1)}\),
    \(j\in\{i\}\cup\Omega_i^{(t+1)}\)
    \ENDFOR
    \ENDFOR
    \STATE \(\widetilde W\gets
\operatorname{off}(\widehat H^{(T)})\)
\STATE \(W\gets
(\widetilde W+\widetilde W^\top)/2\)
\STATE \textbf{return} \(W\)
\end{algorithmic}%
\end{algorithm}

The degree and mass identities give
\begin{equation}
\begin{aligned}
P_s\mathbf 1_n
&=
D_U^{-1}AD_V^{-1}
\bigl(D_V\mathbf 1_m\bigr)\\
&=
D_U^{-1}A\mathbf 1_m
=
\mathbf 1_n,\\[2pt]
P_x\mathbf 1_n
&=
D_X^{-1}XD_F^{-1}
\bigl(D_F\mathbf 1_d\bigr)\\
&=
D_X^{-1}X\mathbf 1_d
=
\mathbf 1_n.
\end{aligned}
\label{eq:app_transition_stochasticity}
\end{equation}
Thus, \(P_s\) and \(P_x\) are nonnegative and row-stochastic on the
retained target-node support. Since \(\beta\in[0,1]\), their fused
operator \(P=(1-\beta)P_s+\beta P_x\) is also nonnegative and
row-stochastic.

\subsection{Ordered Structure-Attribute Paths}
Fusing the two transition operators before propagation allows
structural and attribute-induced transitions to occur within the same
higher-order path. Two propagation steps give
\begin{equation}
\begin{aligned}
P^2
&=
(1-\beta)^2P_s^2
+
\beta(1-\beta)P_sP_x\\
&\quad+
\beta(1-\beta)P_xP_s
+
\beta^2P_x^2.
\end{aligned}
\label{eq:app_ordered_paths}
\end{equation}
The first and last terms represent two consecutive structural or
attribute-induced transitions. The middle terms are ordered cross-view
compositions: \(P_sP_x\) performs a structural transition followed by
an attribute-induced transition, whereas \(P_xP_s\) performs them in
the reverse order. Higher powers of \(P\) extend the same construction
to longer ordered sequences. Consequently, fusion before propagation
captures order-sensitive structure-attribute paths that are absent
when the two transition operators are propagated independently and
only their final affinity graphs are combined.

\subsection{Stepwise Sparse Diffusion}
The entry \(\widehat H_{ij}^{(t)}\) represents the affinity retained
from target node \(i\) to target node \(j\) after iteration \(t\).
Following each restart update, row-wise truncation retains the diagonal
entry and the top-\(k_w\) positive off-diagonal entries of every row in
the pre-truncation affinity state \(R^{(t+1)}\). If fewer than \(k_w\)
positive entries are available, all of them are retained. Ties are
resolved by ascending node index to ensure deterministic output. No row normalization is applied after truncation. Starting from
\(\widehat H^{(0)}=I_n\), multiplication by the row-stochastic operator
\(P\), restart injection, and removal of nonnegative entries ensure
that every retained row has total mass at most one, although its mass
need not equal one. The row-stochasticity established above therefore
applies to \(P_s\), \(P_x\), and \(P\), but not generally to the
retained affinity states.
Because the next restart update uses \(\widehat H^{(t)}\), affinity
mass removed at one iteration does not participate in the following
propagation step. Row-wise truncation after every update is therefore
different from applying sparsification only after the final iteration:
it restricts both the retained support and the higher-order paths that
contribute to later affinity states \cite{DBLP:journals/ieeejas/LinL26}.

\section{Dual-View Encoder Recurrence}
\label{app:dual_view_encoder}

We describe the layer-wise recurrence of the dual-view encoder used in the
offline stage. Let \(D_U=\operatorname{diag}(A\mathbf 1_m)\),
\(D_V=\operatorname{diag}(A^\top\mathbf 1_n)\), and
\(D_W=\operatorname{diag}(W\mathbf 1_n)\). The normalized operators are
\(\bar A=D_U^{-1/2}AD_V^{-1/2}\) and
\(\bar W=D_W^{-1/2}WD_W^{-1/2}\), where inverse entries associated with
zero-degree nodes are set to zero. The initial target and auxiliary
representations are \(H_U^{(0)}=\operatorname{MLP}_x(X)\in\mathbb R^{n\times h}\)
and \(H_V^{(0)}=E_V\in\mathbb R^{m\times h}\), respectively. Since nodes in
\(V\) have no input attributes, \(E_V\) is a trainable embedding matrix.

For each layer \(\ell=0,\ldots,L-1\), the updates are applied sequentially:
\begin{equation}
\begin{aligned}
H_V^{(\ell+1)}
&=
\operatorname{ReLU}\!\left(
\operatorname{LN}\!\left(
\bar A^\top H_U^{(\ell)}\Theta_V^{(\ell)}
+
H_V^{(\ell)}
\right)\right),\\
\widetilde H_U^{(\ell+1)}
&=
\operatorname{ReLU}\!\left(
\operatorname{LN}\!\left(
\bar A H_V^{(\ell+1)}\Theta_U^{(\ell)}
+
H_U^{(\ell)}
\right)\right),\\
H_U^{(\ell+1)}
&=
\operatorname{ReLU}\!\left(
\operatorname{LN}\!\left(
\bar W\widetilde H_U^{(\ell+1)}\Gamma^{(\ell)}
+
\widetilde H_U^{(\ell+1)}
\right)\right),
\end{aligned}
\label{eq:app_dual_view_recurrence}
\end{equation}
where
\(\Theta_V^{(\ell)},\Theta_U^{(\ell)},\Gamma^{(\ell)}
\in\mathbb R^{h\times h}\) are layer-specific trainable matrices.
Each occurrence of \(\operatorname{LN}\) denotes an independent
LayerNorm applied after the message aggregation is combined with its
residual representation and before the ReLU activation. The final target
representation is \(Z=H_U^{(L)}\).

The first two updates retain the original bipartite incidence view.
Specifically, \(\bar A^\top\) propagates target representations to the
auxiliary side, and the newly updated auxiliary representation is then
propagated back to the target side through \(\bar A\), following the
bipartite embedding propagation paradigm \cite{he2020lightgcn}. The third update
introduces the structure-attribute higher-order view through \(\bar W\).
Because it takes \(\widetilde H_U^{(\ell+1)}\) as both its input and
residual representation, this branch refines the incidence-view
representation instead of replacing it. The residual paths also preserve
information from the previous layer while allowing messages from the two
views to be combined at every layer.

Attribute information enters through the initial target representation
\(H_U^{(0)}\) and through the attribute-induced transitions used to
construct \(W\). Thus, the encoder jointly propagates original
cross-type interactions and higher-order structure-attribute affinity.
The recurrence contains no query-dependent variable. Therefore, \(Z\) and
the resulting soft assignment \(S\) are computed once during offline
training and reused for different query nodes without repeated neural
propagation.

\section{Cut-Objective Derivations}
\label{app:sah_derivation}
\subsection{SAH-Ncut: Definition and Soft Relaxation}

The symmetric nonnegative affinity matrix \(W\) has degree matrix
\(D_W=\operatorname{diag}(W\mathbf 1)\) and Laplacian \(L_W=D_W-W\). For a
target-node subset \(G\subseteq U\), let
\(\operatorname{cut}_W(G,U\setminus G)=\sum_{u_i\in G}\sum_{u_j\notin G}W_{ij}\)
be the affinity mass leaving \(G\) and
\(\operatorname{vol}_W(G)=\sum_{u_i\in G}(D_W)_{ii}\) the total affinity mass
incident to \(G\). A partition \(\mathcal G=\{G_1,\ldots,G_K\}\) of \(U\) is
represented by \(Y\in\{0,1\}^{n\times K}\) with \(Y_{ik}=1\) if
\(u_i\in G_k\), and its discrete SAH-Ncut value is
\(\operatorname{SAH\text{-}Ncut}(\mathcal G)=\sum_{k=1}^{K}
\operatorname{cut}_W(G_k,U\setminus G_k)/\operatorname{vol}_W(G_k)\).
Each summand is the fraction of the affinity mass of \(G_k\) spent on nodes
outside \(G_k\), so the criterion is small only when every group is
internally dense and weakly connected to the rest of \(U\). Normalizing by
volume rather than by group size prevents the trivial solution of isolating
a few low-degree nodes, and the criterion is defined for partitions whose
groups are nonempty with positive affinity volume.

Because the groups are disjoint and cover \(U\), we have
\(Y^\top D_WY=\operatorname{diag}(\operatorname{vol}_W(G_1),\ldots,
\operatorname{vol}_W(G_K))\), which is diagonal and positive definite. This
permits the volume-normalized membership matrix
\(F=Y(Y^\top D_WY)^{-1/2}\), whose entries are
\(F_{ik}=1/\sqrt{\operatorname{vol}_W(G_k)}\) for \(u_i\in G_k\) and zero
otherwise, and which satisfies \(F^\top D_WF=I_K\). Writing \(f_k\) for its
\(k\)-th column and using the symmetry of \(W\),
\(f_k^\top L_Wf_k=\frac{1}{2\operatorname{vol}_W(G_k)}\sum_{i,j}
W_{ij}(Y_{ik}-Y_{jk})^2
=\operatorname{cut}_W(G_k,U\setminus G_k)/\operatorname{vol}_W(G_k)\),
where the factor \(1/2\) cancels because the double sum counts every pair
with exactly one endpoint in \(G_k\) twice, while pairs lying entirely
inside or outside \(G_k\) contribute nothing. Summing over the \(K\) groups
gives \(\operatorname{Tr}(F^\top L_WF)
=\operatorname{SAH\text{-}Ncut}(\mathcal G)\), and moving one symmetric
factor around the trace yields the matrix form
\begin{equation}
\operatorname{SAH\text{-}Ncut}(\mathcal G)
=
\operatorname{Tr}\!\left[
(Y^\top D_WY)^{-1}Y^\top L_WY
\right],
\label{eq:app_sah_discrete}
\end{equation}
which depends on \(Y\) only through two \(K\times K\) matrices and is
therefore amenable to relaxation.

Replacing the hard membership matrix by the row-wise soft assignment
matrix \(S\) and setting \(F_S=S(S^\top D_WS)^{-1/2}\), the same trace
identity gives the differentiable objective
\begin{equation}
\mathcal L_{\mathrm{SAH\text{-}Ncut}}
=
\frac{1}{K}
\operatorname{Tr}\!\left[
(S^\top D_WS)^{-1}S^\top L_WS
\right],
\label{eq:app_sah_soft}
\end{equation}
which is defined whenever the \(K\) columns of \(S\) carry linearly
independent degree-weighted mass, so that \(S^\top D_WS\) is nonsingular.
This is the standard differentiable relaxation of the multiclass
normalized cut; what is specific to our setting is the graph it is
evaluated on, namely the sparse higher-order affinity graph that already
fuses cross-type structural transitions with attribute-induced ones rather
than a raw or projected adjacency matrix. Minimizing
Eq.~\eqref{eq:app_sah_soft} thus promotes groups that are compact under
higher-order structure-attribute affinity, not merely under observed
edges. At \(S=Y\) both Gram matrices coincide with their discrete
counterparts, so \(\mathcal L_{\mathrm{SAH\text{-}Ncut}}
=\operatorname{SAH\text{-}Ncut}(\mathcal G)/K\): the relaxation is exact at
hard partitions up to the factor \(1/K\), which averages over groups and
keeps the scale independent of \(K\).

\subsection{OrigBip: Definition and Soft Relaxation}
\label{app:origbip_derivation}

The affinity graph aggregates each auxiliary node into target-side scores
and no longer records which auxiliary node supports a given pair of target
nodes. The second criterion is therefore evaluated directly on the original
bipartite incidences.

For a group \(G_k\), let \(m_{vk}=\sum_{u\in G_k}A_{uv}\) be its incidence
mass on auxiliary node \(v\) and \(d_v=\sum_{u\in U}A_{uv}\) the degree of
\(v\). Since \(A\) is binary, \(m_{vk}\) counts the group members incident
to \(v\) and \(d_v-m_{vk}\) the incident target nodes outside \(G_k\).
Their product expands over incidence pairs as
\(m_{vk}(d_v-m_{vk})=\sum_{u\in G_k}\sum_{u'\in U\setminus G_k}A_{uv}A_{u'v}\),
counting the target-node pairs that \(v\) couples across the boundary of
\(G_k\); taking an arbitrary second endpoint instead gives
\(d_vm_{vk}=(\sum_{u\in G_k}A_{uv})(\sum_{u'\in U}A_{u'v})\), the ordered
pairs at \(v\) whose first endpoint lies in \(G_k\). The former is the
boundary-crossing part of the latter, so their ratio is the fraction of the
pairs anchored in \(G_k\) at \(v\) that leave \(G_k\).

Summing over auxiliary nodes requires a correction, because a node incident
to a large portion of \(U\) couples many target nodes indiscriminately and
would otherwise dominate the sum. We discount each auxiliary node by
\(\omega_v=1/\log_2(2+d_v)\), which lies in \((0,1]\) and decreases with
\(d_v\); the offset keeps \(\omega_v\) well defined at \(d_v=0\), and the
logarithm makes the discount gradual so that moderately shared auxiliary
nodes remain informative. The discrete criterion is then
\(\operatorname{OrigBip}(\mathcal G)=\sum_{k=1}^{K}
\bigl(\sum_{v}\omega_vm_{vk}(d_v-m_{vk})\bigr)/
\bigl(\sum_{v}\omega_vd_vm_{vk}\bigr)\), a degree-discounted,
group-normalized cut ratio in which each auxiliary node acts as a hyperedge
over the target side. Each summand is defined when its denominator is
positive, which holds exactly when \(G_k\) contains at least one target node
with at least one incidence.

Substituting the soft assignment \(S\) for the hard indicator matrix gives
the soft incidence matrix \(M=A^\top S\) with
\(M_{vk}=\sum_{u\in U}A_{uv}S_{uk}\). Row normalization of \(S\) yields
\(\sum_{k}M_{vk}=\sum_{u}A_{uv}\sum_{k}S_{uk}=d_v\), so each auxiliary node
distributes exactly its degree across the \(K\) groups and \(M_{vk}\),
\(d_v-M_{vk}\) play the roles of the incidence mass assigned to group \(k\)
and to its complement. Replacing \(m_{vk}\) by \(M_{vk}\) gives
\begin{equation}
\mathcal L_{\mathrm{OrigBip}}
=
\frac{1}{K}
\sum_{k=1}^{K}
\frac{
\sum_{v\in V}\omega_vM_{vk}(d_v-M_{vk})
}{
\sum_{v\in V}\omega_vd_vM_{vk}
}.
\label{eq:app_origbip_soft}
\end{equation}

Two properties follow. First, mass conservation implies
\(0\leq M_{vk}\leq d_v\) and hence
\(0\leq M_{vk}(d_v-M_{vk})\leq d_vM_{vk}\) for every \(v\) and \(k\);
summing with the nonnegative weights \(\omega_v\) shows that every group
ratio in Eq.~\eqref{eq:app_origbip_soft} lies in \([0,1]\) whenever its
denominator is positive, so \(0\leq\mathcal L_{\mathrm{OrigBip}}\leq1\).
A value near \(0\) means the auxiliary nodes supporting a group are used
almost exclusively by that group, whereas a value near \(1\) means the
support is shared with the rest of the target side. Second, at \(S=Y\) we
have \(M_{vk}=(A^\top Y)_{vk}=m_{vk}\), so
Eq.~\eqref{eq:app_origbip_soft} reduces to the discrete criterion divided
by \(K\), matching the exactness established for
Eq.~\eqref{eq:app_sah_soft}.

Both quantities in Eq.~\eqref{eq:app_origbip_soft} are read off from \(A\),
\(S\), and the auxiliary-node degrees: forming \(M=A^\top S\) costs one
sparse product and the group ratios follow from a single pass over \(V\), so
no target-side projection such as \(AA^\top\) is built at any point. Beyond
efficiency, a projection records only how strongly two target nodes are
coupled, whereas the incidence form retains how much of each auxiliary
node's support each group receives. This is the same quantity that the
online boundary criterion reuses, with the group replaced by the current
community and \(m_{vk}\) by the maintained incidence counts.

The two objectives constrain different boundaries and are therefore
complementary. Eq.~\eqref{eq:app_sah_soft} penalizes affinity mass leaving
a group after structural and attribute transitions have been fused,
propagated, and truncated, making it sensitive to multi-step association
that no single edge exhibits, while Eq.~\eqref{eq:app_origbip_soft}
penalizes shared support at the level of individual auxiliary nodes, which
that aggregation necessarily discards. A group can thus score well under
one criterion and poorly under the other: nodes reachable through many
indirect paths may share few auxiliary nodes, and nodes co-occurring at the
same auxiliary nodes may be distant once attribute transitions are taken
into account.

\section{Offline-Online Correspondence of BLC}
\label{app:BLC}
This part establishes how the two components of BLC inherit the
cohesiveness semantics of the offline cut objectives. The analysis
considers a nonempty proper set \(C\subset U\) for which the affinity
volumes of \(C\) and \(\bar C=U\setminus C\), as well as the
original-incidence volume of \(C\), are nonzero.

\paragraph{Higher-order affinity correspondence.}
A hard partition is represented by
\(Y\in\{0,1\}^{n\times K}\), where each row contains one nonzero entry
and \(C_k=\{u\in U:Y_{uk}=1\}\) denotes group \(k\). For the symmetric
nonnegative affinity graph \(W\), define
\(D_W=\operatorname{diag}(W\mathbf 1_n)\) and \(L_W=D_W-W\).
Under the hard assignment,
\(Y^\top D_WY\) is diagonal, with its \(k\)-th diagonal entry equal to
\(\operatorname{vol}_W(C_k)\). Moreover,
the \(k\)-th diagonal entry of \(Y^\top L_WY\) is
\(\operatorname{cut}_W(C_k,\bar C_k)\). Therefore, the hard-assignment
form of SAH-Ncut is
\begin{equation}
\begin{aligned}
\mathcal L_{\mathrm{SAH\text{-}Ncut}}(Y)
&=
\frac{1}{K}
\operatorname{Tr}\!\left[
(Y^\top D_WY)^{-1}Y^\top L_WY
\right]\\
&=
\frac{1}{K}
\sum_{k=1}^{K}
\theta_W(C_k),
\end{aligned}
\label{eq:app_sah_groupwise}
\end{equation}
where
\(\theta_W(C)=
\operatorname{cut}_W(C,\bar C)/
\operatorname{vol}_W(C)\)
is the one-sided group-wise affinity ratio.

The online affinity component uses conductance rather than the
one-sided ratio. Since the affinity cut is symmetric, its relation to
the group-wise SAH-Ncut ratio is
\begin{equation}
\begin{aligned}
\phi_W(C)
&=
\frac{
\operatorname{cut}_W(C,\bar C)
}{
\min\{
\operatorname{vol}_W(C),
\operatorname{vol}_W(\bar C)
\}
}\\
&=
\max\{
\theta_W(C),
\theta_W(\bar C)
\}.
\end{aligned}
\label{eq:app_sah_conductance_relation}
\end{equation}
Hence, \(\phi_W(C)=\theta_W(C)\) when
\(\operatorname{vol}_W(C)\leq\operatorname{vol}_W(\bar C)\);
otherwise, it equals \(\theta_W(\bar C)\). Conductance thus preserves
the affinity-cut semantics of SAH-Ncut while making the online
evaluation invariant to exchanging \(C\) and its complement.

\paragraph{Original-incidence correspondence.}
For auxiliary node \(v\), define
\(d_v=\sum_{u\in U}A_{uv}\) and
\(\omega_v=1/\log_2(2+d_v)\). Under the hard assignment,
the incidence matrix \(M=A^\top Y\) satisfies
\(M_{vk}=\sum_{u\in U}A_{uv}Y_{uk}
=\sum_{u\in C_k}A_{uv}=m_v(C_k)\).
Substituting this identity into the \(k\)-th group-wise OrigBip ratio
gives exactly
\begin{equation}
\psi_A(C_k)
=
\frac{
\sum_{v\in V}
\omega_vm_v(C_k)
\bigl(d_v-m_v(C_k)\bigr)
}{
\sum_{v\in V}
\omega_vd_vm_v(C_k)
}.
\label{eq:app_origbip_correspondence}
\end{equation}
Consequently,
\(\mathcal L_{\mathrm{OrigBip}}(Y)
=K^{-1}\sum_{k=1}^{K}\psi_A(C_k)\).
Unlike the affinity component, no symmetrization or alternative
normalization is introduced: the online score \(\psi_A(C)\) is exactly
the set-wise form of the offline group-wise OrigBip ratio.

The correspondence concerns the two offline cut objectives.
SAH-Ncut and OrigBip average group-wise ratios over a global
partition, whereas BLC evaluates a single query community during
online expansion. In addition, the orthogonality regularizer has no
set-wise online counterpart because it controls overlap and utilization
across all latent groups. Thus, BLC is not identical to the complete
offline objective; it transfers the higher-order affinity and
original-incidence cohesiveness criteria from offline partition
learning to online community evaluation.

\section{Complete Procedures and Complexity}

\subsection{Complete Offline Learning Procedure}

Algorithm~\ref{alg:offline_learning} summarizes the offline learning
procedure with the preconstructed structure-attribute higher-order
affinity graph fixed throughout training. It first computes the
normalized graph quantities and then, at each epoch, propagates
target-node representations through the original
\(U\!\rightarrow\!V\!\rightarrow\!U\) incidence paths before refining
them over the higher-order affinity graph. The learned target-node
representations are mapped to soft latent-group assignments, from which
SAH-Ncut, OrigBip, and orthogonality losses are jointly optimized to
preserve higher-order affinity cohesiveness, original-incidence
cohesiveness, and distinct latent groups, respectively. After
optimization, a final forward pass produces the target-node
representations and soft latent-group assignments cached for online
community search.

\begin{algorithm}[t]\small
\caption{\small Complete Offline Learning Procedure}
\label{alg:offline_learning}
\begin{algorithmic}[1]
\REQUIRE Incidence matrix \(A\), target attributes \(X\), affinity
graph \(W\)

\ENSURE Target representations \(Z\), soft assignments \(S\)

\STATE Compute normalized matrices \(\bar A,\bar W\), affinity
Laplacian \(L_W\), auxiliary degrees \(d_v\), and weights \(\omega_v\)

\FOR{\(e=1,\ldots,N_{\mathrm{ep}}\)}
    \STATE \(H_U^{(0)}\gets\operatorname{MLP}_x(X)\);
    \(H_V^{(0)}\gets E_V\)

    \FOR{\(\ell=0,\ldots,L-1\)}
        \STATE \(H_V^{(\ell+1)}
        \gets\operatorname{ReLU}\!\left(
        \bar A^\top H_U^{(\ell)}
        \Theta_V^{(\ell)}
        +H_V^{(\ell)}\right)\)
        \STATE \(\widetilde H_U^{(\ell+1)}
        \gets\operatorname{ReLU}\!\left(
        \bar A H_V^{(\ell+1)}
        \Theta_U^{(\ell)}
        +H_U^{(\ell)}\right)\)
        \STATE \(H_U^{(\ell+1)}
        \gets\operatorname{ReLU}\!\left(
        \bar W\widetilde H_U^{(\ell+1)}
        \Gamma^{(\ell)}
        +\widetilde H_U^{(\ell+1)}\right)\)
    \ENDFOR

    \STATE \(Z\gets H_U^{(L)}\);
    \(S\gets\operatorname{softmax}_{\mathrm{row}}(Z\Theta_c)\)
    \STATE \(M\gets A^\top S\)
    \STATE Compute
    \(\mathcal L_{\mathrm{SAH\text{-}Ncut}}\) from \(S,D_W,L_W\)
    \STATE Compute
    \(\mathcal L_{\mathrm{OrigBip}}\) from \(M,d_v,\omega_v\)
    \STATE Compute \(\mathcal L_{\mathrm{orth}}\) from \(S\)
    \STATE \(\mathcal L\gets
    \mathcal L_{\mathrm{SAH\text{-}Ncut}}
    +\lambda_b\mathcal L_{\mathrm{OrigBip}}
    +\lambda_0\mathcal L_{\mathrm{orth}}\)
\ENDFOR
\STATE Recompute \(Z\) and \(S\) through one final forward pass
\STATE \textbf{return} \(Z,S\)
\end{algorithmic}
\end{algorithm}

\subsection{Complete Online Search Procedure}

Algorithm~\ref{alg:online_search} summarizes the complete online search
procedure. Given incidence matrix \(A\), affinity graph \(W\), a query node
\(q\), and a size budget \(k_c\), the algorithm initializes the
community with \(q\).At each expansion round, the frontier combines candidates supported
by the original incidence structure with candidates recalled from
the learned representations. All candidates are ranked using the
online candidate-scoring formula, which combines representation
similarity, local higher-order affinity, and the change in BLC. The operator
\(\operatorname{FIRSTPASS}_{\psi_A}\) scans this order and returns the
first candidate satisfying the OrigBip-aligned structural screening
formula, which limits the admissible one-step deterioration in
original-incidence cohesiveness. It returns \(\emptyset\) when the ranked
list is empty or no candidate passes the screen. After an accepted
node is added, the frontier and local statistics are updated for the
next round. Score ties are resolved by ascending node index. The
search terminates when \(|C|=k_c\) or no admissible expansion remains.

\begin{algorithm}\small
\caption{\small BLC-guided Online Community Search}
\label{alg:online_search}
\begin{algorithmic}[1]
\REQUIRE Incidence matrix \(A\), affinity graph \(W\), query node \(q\), size budget \(k_c\)
\ENSURE Query community \(C_q\)
\STATE \(C\gets\{q\}\); initialize the frontier and local affinity-incidence statistics
\WHILE{\(|C|<k_c\)}
    \STATE \(\mathcal F(C)\gets\mathcal B_A(C)\cup\mathcal R_Z(C)\)
    \STATE \(\pi\gets\operatorname{SORTDESC}\!\left(
    \mathcal F(C),\operatorname{score}(q,\cdot\mid C)\right)\)
    \STATE \(u^\ast\gets
\operatorname{FIRSTPASS}_{\psi_A}(\pi,C,\delta_0)\)
    \IF{\(u^\ast=\emptyset\)}
        \STATE \textbf{break}
    \ENDIF
    \STATE \(C\gets C\cup\{u^\ast\}\); update the frontier and local statistics
\ENDWHILE
\STATE \textbf{return} \(C_q\gets C\)
\end{algorithmic}
\end{algorithm}

\subsection{Complexity Analysis}
\label{app:online_complexity}

We analyze the online cost for a single query, which reuses the
offline results above. Here $N$ bounds the candidate-frontier size and
$K$ denotes the number of latent groups. During expansion, we maintain
$\operatorname{cut}_W(C,\bar C)$, $\operatorname{vol}_W(C)$,
$\operatorname{vol}_W(\bar C)$, the running sum $\sum_{u'\in C}S_{u'}$
defining the prototype $g(C,q)$, the incidence counts $m_v(C)$, and, for
every frontier node $u$, the three scalars $s_W(u,C)=\sum_{i\in C}W_{ui}$,
$\operatorname{loc}_W(u,C)=\max_{u'\in C}W_{uu'}$, and
$t_u(C)=\sum_{v\in N(u)}\omega_vm_v(C)$. Adding $u$ updates the affinity
cut to $\operatorname{cut}_W(C,\bar C)+d_W(u)-2s_W(u,C)$, the volume of
$C$ to $\operatorname{vol}_W(C)+d_W(u)$, and that of $\bar C$ to
$\operatorname{vol}_W(\bar C)-d_W(u)$, which gives $\phi_W(C\cup\{u\})$
in constant time. The numerator and denominator of $\psi_A$ change by
$b_u-2t_u(C)$ and $a_u$, where $a_u$ and $b_u$ are the cached
query-independent constants, so $\psi_A(C\cup\{u\})$ is also obtained in
constant time. Hence $\Delta_{\mathrm{BLC}}(u\mid C)$ costs $O(1)$ per
candidate, and only the similarity against $g(C,q)$ costs $O(K)$;
the gate of Eq.~(16) reuses the value $\psi_A(C\cup\{u\})$ already
computed for ranking. These statistics are refreshed once per accepted
node rather than once per candidate: when $u^\ast$ is accepted, $s_W$ and
$\operatorname{loc}_W$ are updated along its at most $k_w$ affinity
edges, and a single scan of $\{(v,u):v\in N(u^\ast),u\in N(v)\}$
increments $m_v(C)$ and adds $\omega_v$ to the affected $t_u(C)$. This is
the same scan that extends $\mathcal B_A(C)$, so frontier and statistics
maintenance share one traversal, and each inspected incidence either
refreshes a node already in the frontier or inserts a new one. Scoring
$N$ candidates and fully sorting them therefore costs $O(N(K+\log N))$
per expansion round, the gate scan is linear and does not change this
bound, and the maintenance step is charged once per round instead of
once per candidate. Since at most $k_c-1$ nodes are added, the per-query
online complexity is $O(k_cN(K+\log N))$.

\begin{table*}[t]
\centering

\def\cmark{\textcolor{green!50!black}{\ensuremath{\checkmark}}}
\def\xmark{\textcolor{red!80!black}{\ensuremath{\times}}}

\small
\setlength{\tabcolsep}{0pt}
\renewcommand{\arraystretch}{1.15}

\begin{tabular*}{\textwidth}{@{\extracolsep{\fill}}llcccccc@{}}
\toprule
\multirow{2}{*}{Category}
  & \multirow{2}{*}{Method}
  & Learning-
  & Attribute-
  & Higher-
  & Label-
  & Bipartite-
  & Reusable \\
  & 
  & based
  & aware
  & order
  & free
  & specific
  & offline rep. \\
\midrule

\multirow{3}{*}{Rule-based search}
  & TOP-r
  & \xmark & \xmark & \cmark & \cmark & \cmark & \xmark \\
  & K-wing
  & \xmark & \xmark & \cmark & \cmark & \cmark & \xmark \\
  & Bitruss
  & \xmark & \xmark & \cmark & \cmark & \cmark & \xmark \\
\addlinespace[2pt]
\midrule

\multirow{5}{*}{Learning-based search}
  & AQD-GNN
  & \cmark & \cmark & \xmark & \xmark & \xmark & \xmark \\
  & COCLEP
  & \cmark & \cmark & \xmark & \xmark & \xmark & \xmark \\
  & CommunityDF
  & \cmark & \cmark & \xmark & \xmark & \xmark & \xmark \\
  & NCSAC
  & \cmark & \cmark & \xmark & \xmark & \xmark & \xmark \\
  & SCSAH
  & \cmark & \cmark & \cmark & \xmark & \xmark & \xmark \\
\addlinespace[2pt]
\midrule

\multirow{3}{*}{Attributed clustering}
  & TPO
  & \xmark & \cmark & \cmark & \cmark & \cmark & \cmark \\
  & DeepCC
  & \cmark & \cmark & \xmark & \cmark & \cmark & \cmark \\
  & HOPE+
  & \xmark & \cmark & \cmark & \cmark & \cmark & \cmark \\
\addlinespace[2pt]
\midrule

Ours
  & \textbf{\ourname}
  & \cmark & \cmark & \cmark & \cmark & \cmark & \cmark \\
\bottomrule
\end{tabular*}

\caption{Comparison of \ourname\ with the eleven baselines along six
design dimensions.}
\label{tab:app_baseline_comparison}
\end{table*}

\section{Detailed Experimental Setup}
\label{app:setup}

\noindent\textbf{The Comparison of SOTA Methods.} 
Table~\ref{tab:app_baseline_comparison} contrasts the three families along
whether membership comes from a trained model rather than a fixed structural
rule, whether attributes participate in forming the community, whether motifs
or higher-order proximity beyond single edges are used explicitly, whether
training needs ground-truth membership, whether the model targets the two-sided
structure of a bipartite graph, and whether the learned representation is
independent. Rule-based methods gain higher-order guarantees from a fixed
motif definition and need no labels, but ignore attributes. Learning-based
search methods use attributes, yet require ground-truth membership and condition
their representations on the query, so nothing is shared across queries.
Clustering methods learn independent representations without labels, but
partition the whole graph and need an additional selection step to answer a
query. \ourname\ combines all six: the structure-attribute higher-order
affinity graph and the soft assignment are learned offline without community
labels, and the query enters only during online expansion.

\noindent\textbf{Datasets.} 
We evaluate \ourname\ on six real-world attributed bipartite
graphs from citation, social-network, review, recommendation,
and co-appearance domains\cite{yang2024tpo,xu2019deepcc,DBLP:journals/ieeejas/LinL26,ye2023topr,lakhotia2023parallelpeeling,wang2022distributedbitruss}. Cora and CiteSeer are
constructed from citation networks by partitioning publications
into two node sets and retaining cross-partition citation links.
Their target-side attributes are bag-of-words representations
of paper content, while the labels indicate research topics.
Flickr is derived from an attributed social network by
partitioning users into two sides and preserving their
cross-partition social connections; user tags provide
attributes, and interest groups define the ground-truth
communities. Google is constructed from Google Maps reviews,
where users and restaurants form the two node types and review
records define their interactions. MovieLens is a
user-movie recommendation network in which edges represent
ratings, user profiles provide target-side attributes, and
occupations define the ground-truth communities. Marvel
contains characters and comic books, with an edge indicating
that a character appears in a comic book; the provided
character groups are used as ground truth. Across all datasets,
\(U\) is treated as the query side, and its ground-truth labels
are used only for evaluation. 

\noindent\textbf{Baselines.}
We adapt
AQD-GNN~\cite{jiang2022qdgnn},
COCLEP~\cite{li2023coclep}, NCSAC~\cite{lin2025ncsac}, and
CommunityDF~\cite{chen2025communitydf} from attributed
single-graph community search. For all three methods, the
bipartite graph is converted into the same target-side
shared-neighbor graph with adjacency
\(B=\operatorname{off}(AA^\top)\), where \(B_{ij}\) is the
number of auxiliary nodes shared by \(u_i\) and \(u_j\).
Only nonzero off-diagonal entries are retained, and each
baseline applies its originally specified graph normalization.
The resulting graph, the original target-side attributes
\(X\), and query node \(q\) are supplied to the corresponding
model. This conversion depends only on the original input
\(A\) and \(X\); it does not use ground-truth memberships. After this common input conversion, the original
architecture, objective, and community extraction procedure of
each baseline are preserved.

SCSAH~\cite{ding2026scsah} is designed for attributed
heterogeneous information networks and therefore receives the
original bipartite graph without homogeneous conversion. The
two sides are retained as distinct node types, the incidence
edges constitute the cross-type relation, and
\(U\!\rightarrow\!V\!\rightarrow\!U\) is used as the target-side meta-path.
Queries and returned community members are restricted to
\(U\). We introduce no artificial node types, relations, or
meta-paths; node types without observed attributes follow the
feature-initialization protocol of the official implementation.
This configuration allows SCSAH to exploit the heterogeneous
interactions present in the bipartite graph while preserving
its original learning and search pipeline.

TPO~\cite{yang2024tpo}, DeepCC~\cite{xu2019deepcc}, and
HOPE+~\cite{yang2024hopeplus} perform global bipartite
clustering rather than query-dependent community search.
TPO receives both \(A\) and \(X\), whereas DeepCC and HOPE+
use their originally specified structural bipartite inputs.
For every method requiring a cluster number, \(K\) is set to
the number of ground-truth target-side communities; this
reveals only the number of classes and not their node
memberships. Each method is run once per dataset to obtain a
partition
\(\mathcal P=\{P_1,\ldots,P_K\}\) of \(U\). Given query
\(q\), its adapted output is the unique cluster
\(P_{c(q)}\in\mathcal P\) containing \(q\), and the same
partition is reused across all queries.

We retain the complete cluster returned by each clustering
baseline instead of resizing it using the query-specific
budget \(k_c\), because such resizing would introduce an
additional retrieval heuristic absent from the original
methods. All learning-based baselines use the common data splits and
query sets, and their hyperparameters are selected on the
validation set from the ranges recommended by their authors.
Test-community memberships are never used for graph
conversion, parameter selection, or output post-processing.
Except for the adaptations stated above, all methods follow
their official implementations.

\begin{table*}[t]
\centering
\small
\renewcommand{\arraystretch}{1.15}
\setlength{\tabcolsep}{4pt}
\begin{tabular*}{\textwidth}{@{\extracolsep{\fill}}lccccccccc@{}}
\toprule
\textbf{Dataset} & \textbf{Weight Decay} & \textbf{Epochs} & $\boldsymbol{\beta}$ & $\boldsymbol{r}$ & $\boldsymbol{T}$ & $\boldsymbol{\lambda_b}$ & $\boldsymbol{\lambda_o}$ & $\boldsymbol{\eta_s}$ & $\boldsymbol{\delta_0}$ \\
\midrule
Cora & $1\times10^{-4}$ & 25 & 0.80 & 0.12 & 8 & 0.80 & 3.00 & 0.90 & 0.50 \\
Flickr & $1\times10^{-4}$ & 86 & 0.35 & 0.25 & 4 & 0.50 & 0.50 & 0.70 & 0.05 \\
CiteSeer & $1\times10^{-4}$ & 220 & 0.85 & 0.20 & 3 & 0.02 & 0.50 & 0.70 & 0.02 \\
MovieLens & $1\times10^{-4}$ & 100 & 0.20 & 0.20 & 1 & 0.40 & 0.70 & 0.70 & 0.03 \\
Google & $1\times10^{-4}$ & 25 & 0.50 & 0.25 & 1 & 0.30 & 0.05 & 0.70 & 0.05 \\
Marvel & $1\times10^{-4}$ & 60 & 0.85 & 0.20 & 4 & 0.50 & 0.02 & 0.80 & 0.05 \\
\bottomrule
\end{tabular*}
\caption{Final hyperparameter configurations.}
\label{tab:hyperparameter}
\end{table*}

\noindent\textbf{Metrics.} For each query, let $\mathcal{G}_q$ denote the ground-truth community and $\mathcal{C}_q$ denote the retrieved community. We compare them using three standard metrics ranging from $0$ to $1$, with higher values indicating better retrieval quality: (1) F1-score (F1), the harmonic mean of precision and recall balancing correctness and completeness, defined as $\mathrm{F1} = \frac{2|\mathcal{C}_q \cap \mathcal{G}_q|}{|\mathcal{C}_q| + |\mathcal{G}_q|}$; (2) Jaccard Similarity (JAC), measuring the overlap relative to their union, computed as $\mathrm{JAC} = \frac{|\mathcal{C}_q \cap \mathcal{G}_q|}{|\mathcal{C}_q \cup \mathcal{G}_q|}$; and (3) Normalized Mutual Information (NMI), quantifying the agreement between binary community-membership assignments while accounting for membership uncertainty, formulated as $\mathrm{NMI} = \frac{2 I(Y_q; \hat{Y}_q)}{H(Y_q) + H(\hat{Y}_q)}$, where $Y_q$ and $\hat{Y}_q$ are the binary membership assignments for $\mathcal{G}_q$ and $\mathcal{C}_q$, respectively, $I(\cdot;\cdot)$ denotes mutual information, and $H(\cdot)$ denotes entropy~\cite{wang2024scalable,chen2025communitydf} . The reported metric results are averaged over all evaluated queries. To summarize the overall performance across multiple datasets, let $\mathcal{D}$ denote the set of evaluated datasets and $\mathcal{M}=\{\mathrm{F1}, \mathrm{JAC}, \mathrm{NMI}\}$ denote the set of metrics. For a method $m$, its average rank on a specific metric $q \in \mathcal{M}$ across all datasets is defined as $R_q(m) = \frac{1}{|\mathcal{D}|} \sum_{d \in \mathcal{D}} \operatorname{rank}_{d,q}(m)$, where $\operatorname{rank}_{d,q}(m)$ represents the position of $m$ when all methods are sorted in descending order based on metric $q$ on dataset $d$. The final average rank of method $m$ is then formulated as the macro-average across all metrics, $\operatorname{AvgRank}(m) = \frac{1}{|\mathcal{M}|} \sum_{q \in \mathcal{M}} R_q(m)$, where a lower value indicates better overall retrieval performance \cite{DBLP:journals/tkde/LinWLLQZ25}.All algorithms are conducted on a Linux server equipped with an Intel Xeon(R) Silver 4210 CPU (@2.20GHz), 1 TB RAM, and an NVIDIA RTX A4000 GPU with 16 GB memory.

\noindent\textbf{Parameters.}
Table~\ref{tab:hyperparameter} summarizes the dataset-specific
hyperparameters. Weight decay controls $\ell_2$ regularization on the
trainable parameters and mitigates overfitting, and the number of epochs is
the offline training budget. The coefficient $\beta$ balances the structural
and attribute-induced transitions in the fused random-walk operator. The
restart probability $r$ controls the trade-off between higher-order
propagation and retaining source-specific information. The propagation depth
$T$ specifies the total number of restart-diffusion iterations and thus
determines the effective order of captured affinities. The coefficient
$\lambda_b$ weights the original-incidence normalized-cut loss relative to the
SAH-Ncut objective, while $\lambda_0$ controls the orthogonality
regularization imposed on the soft group assignments. In online search,
$\eta_s$ balances higher-order affinity cohesiveness and original bipartite
structural cohesiveness within BLC, and $\delta_0$ specifies the permitted
one-step deterioration of original-incidence cohesiveness during structural
screening. The online parameters show moderate variation, with $\eta_s$ in $[0.70, 0.90]$ and $\delta_0$ in $[0.02, 0.05]$ for five datasets, while Cora raises $\delta_0$ to $0.50$. The offline parameters vary more: $\beta$ ranges from $0.20$ on MovieLens to $0.85$ on CiteSeer and Marvel, $r$ spans $[0.12, 0.25]$, and $\lambda_b$ spans $[0.02, 0.80]$, indicating that the two-view balance and cut-objective weighting remain dataset-dependent.

\section{Additional Experimental Evaluation}
\label{app:ADD}

\begin{figure}[t]
    \centering
    \includegraphics[width=1\linewidth]{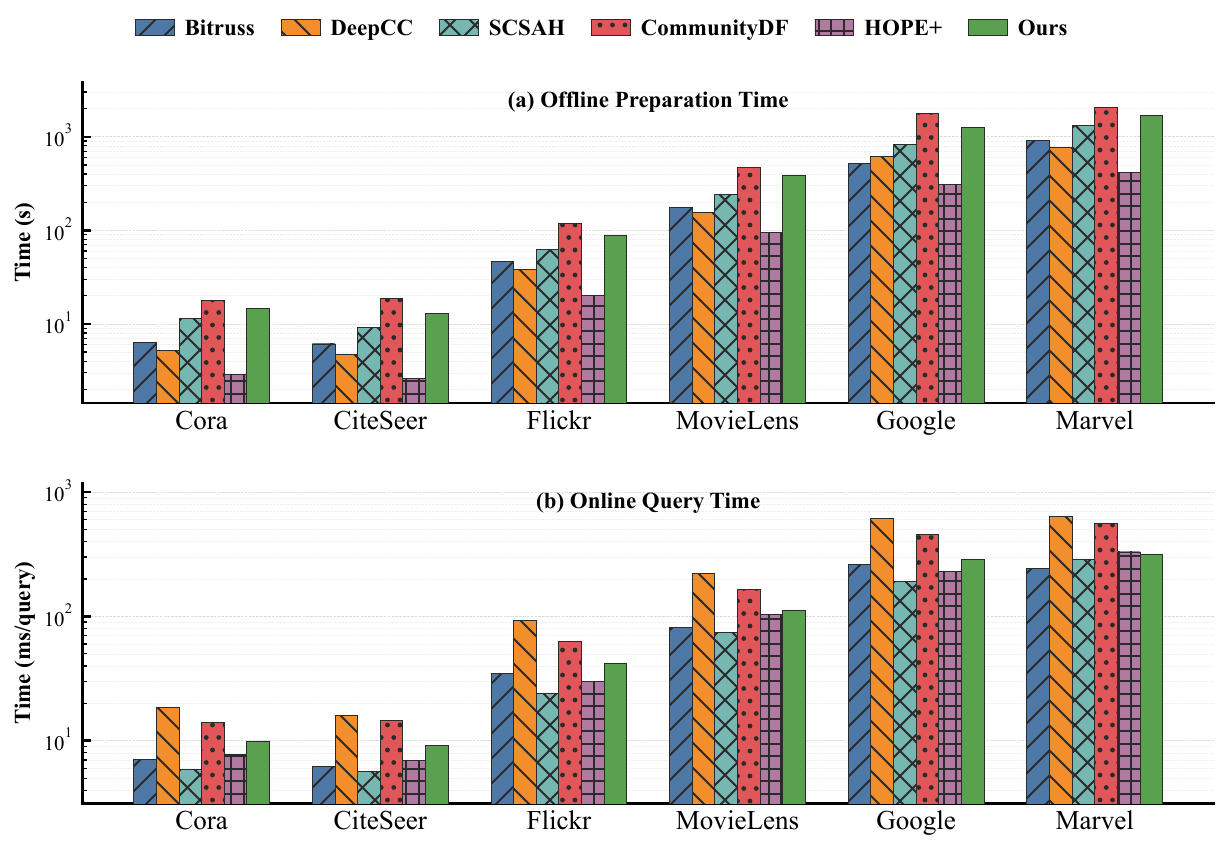}
    \caption{Efficiency comparison of offline preparation time and online query time across six datasets, with time reported on a logarithmic scale.}
    \label{fig:efficiency}
\end{figure}

\begin{figure*}[t]
\centering
\setlength{\tabcolsep}{2pt}
\renewcommand{\arraystretch}{0.85}
\begin{tabular}{@{}ccc@{}}
\includegraphics[width=0.31\textwidth]
    {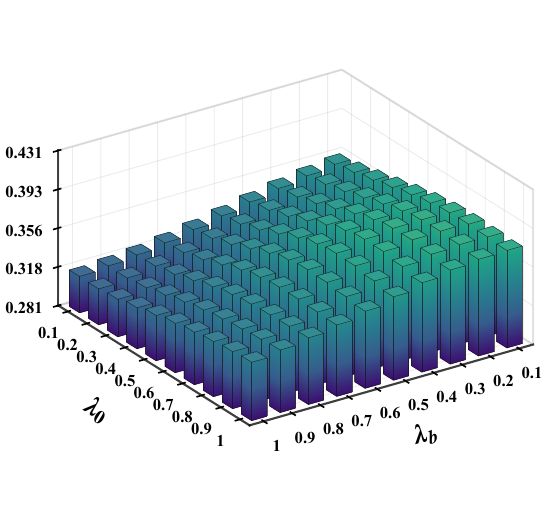}
&
\includegraphics[width=0.31\textwidth]
    {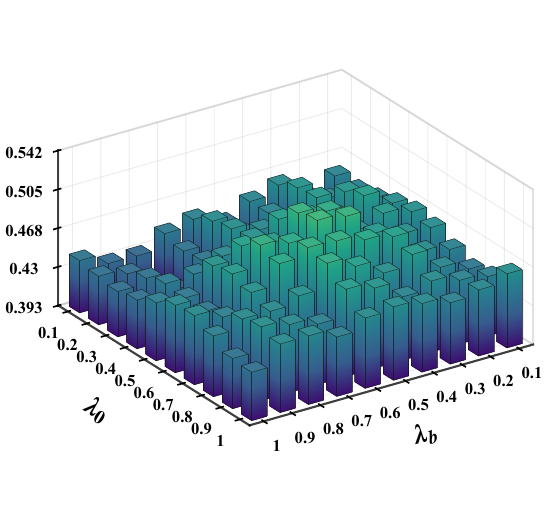}
&
\includegraphics[width=0.31\textwidth]
    {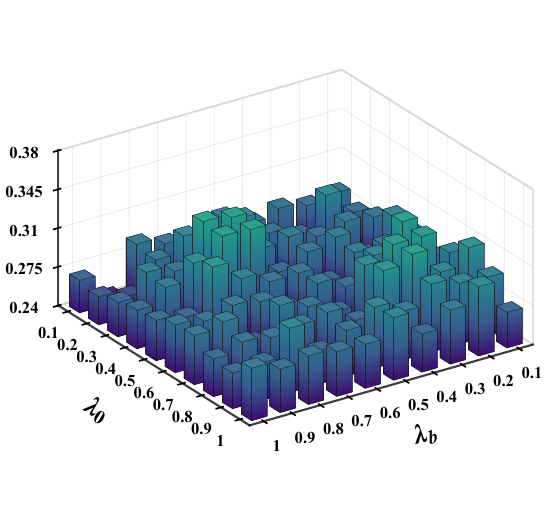}
\\[-1mm]
(a) CiteSeer
&
(b) Cora
&
(c) Flickr
\\[0.5mm]
\includegraphics[width=0.31\textwidth]
    {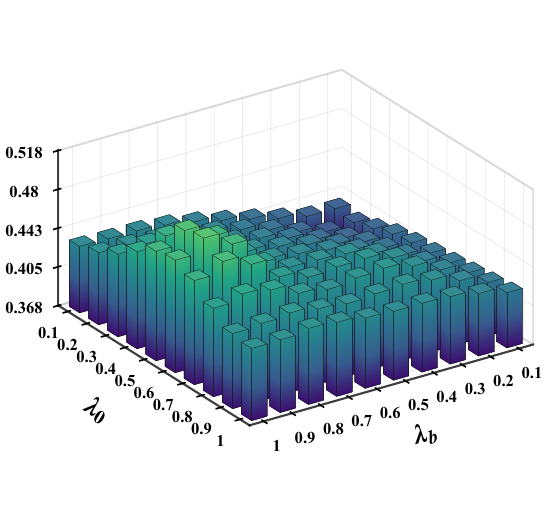}
&
\includegraphics[width=0.31\textwidth]
    {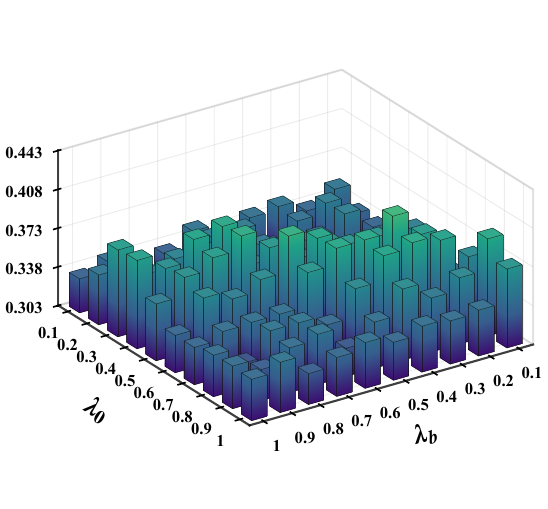}
&
\includegraphics[width=0.31\textwidth]
    {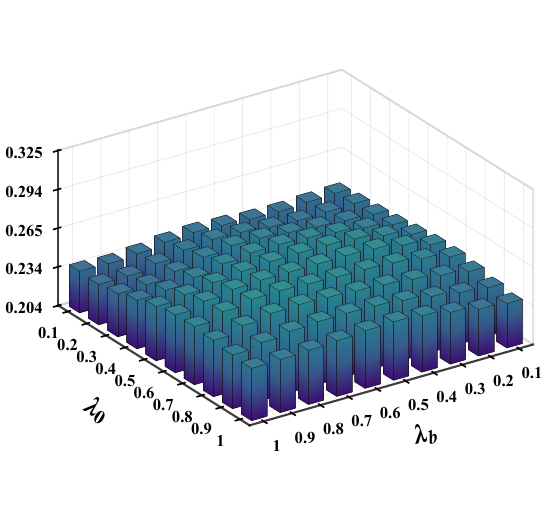}
\\[-1mm]
(d) Google
&
(e) Marvel
&
(f) MovieLens
\end{tabular}
\caption{Sensitivity of F1-score to the loss weights
\(\lambda_b\) and \(\lambda_0\) on six datasets.}
\label{fig:parameter_sensitivity}
\end{figure*}

\begin{figure}[t]
    \centering
    \includegraphics[width=1\linewidth]{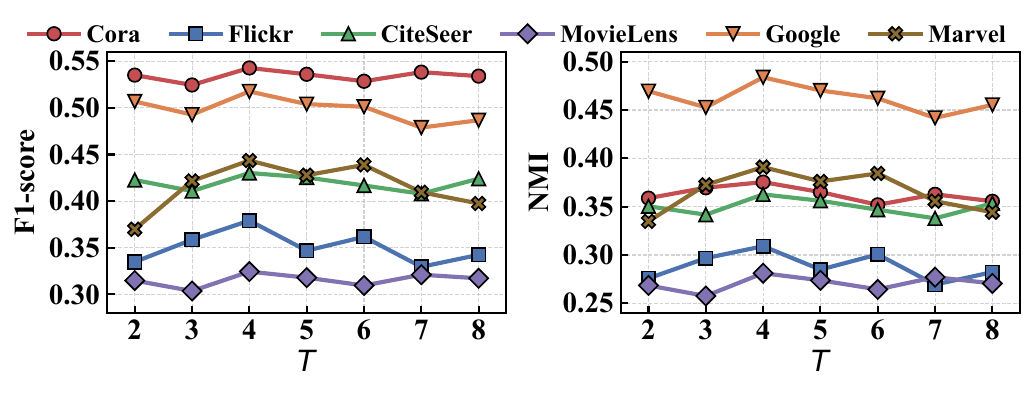}
    \caption{Sensitivity of F1-score and NMI to the number of random-walk
steps \(T\) on six datasets.}
    \label{fig:T}
\end{figure}

\subsection{Efficiency Evaluation}
All methods are evaluated under the same hardware and runtime
configuration. For each dataset, we uniformly sample 100
eligible target-side query nodes without replacement using a
fixed random seed, and use identical queries and
query-specific size budgets for all methods. Offline
preparation time covers the complete pre-query workload of
each method, including preprocessing, graph construction,
representation learning, and index construction when
applicable. For online evaluation, each query is warmed up once
and subsequently timed over three repetitions; the repetitions
are averaged per query, and Figure~\ref{fig:efficiency} reports
the mean over all 100 queries. Although \ourname\ requires more
offline preparation than several lightweight baselines because
of higher-order affinity construction and dual-view learning. Once prepared, \ourname\ maintains sub-second mean
query latency across all six datasets, consistently runs faster
than DeepCC and CommunityDF, and remains within the same order
of magnitude as Bitruss, SCSAH, and HOPE+. Together with the
effectiveness gains reported in the main text, these results
demonstrate a favorable effectiveness-efficiency trade-off:
the reusable representations and search structures absorb the
principal computation offline, while online search requires
only candidate recall, incremental community-cohesiveness
evaluation, and structural screening without specific
neural propagation.

\begin{figure*}
    \centering
    \includegraphics[width=1\linewidth]{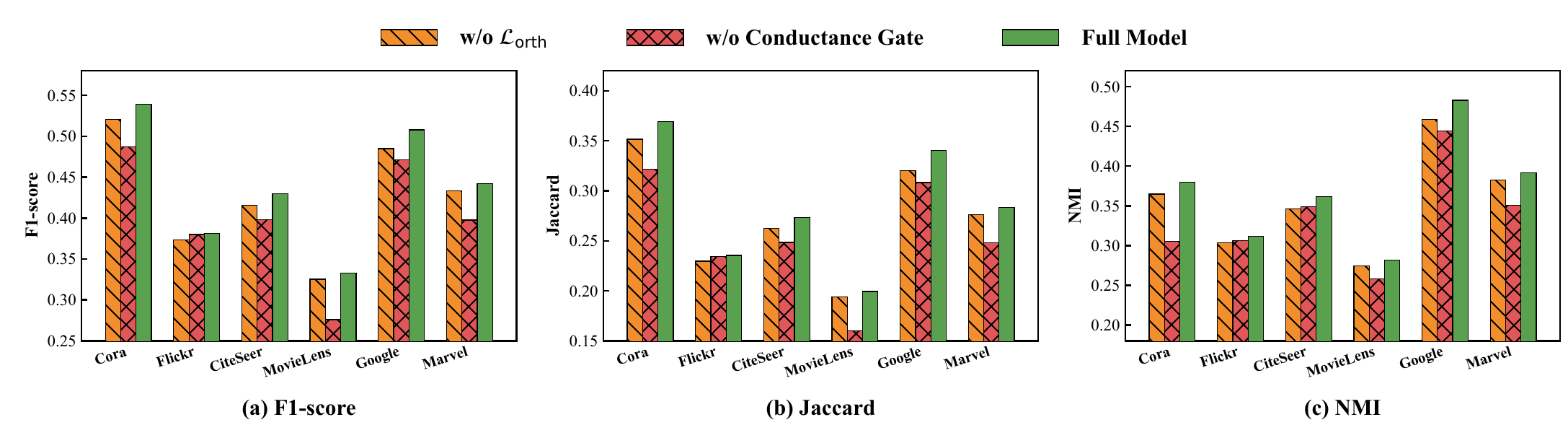}
    \caption{Ablation study of the orthogonality regularizer and the
    conductance gate.(Best viewed in color)}
    \label{fig:fig:ablation_supp}
\end{figure*}

\begin{table}[t]
\renewcommand{\arraystretch}{1.2}
\resizebox{1.0\linewidth}{!}{
\begin{tabular}{c|ccc|ccc}
\hline
\small
\rule{0pt}{10pt}
\multirow{2}{*}{\textbf{Dataset}} & \multicolumn{3}{c|}{\textbf{Traditional Ncut}} & \multicolumn{3}{c}{\textbf{SAH-Ncut}} \\
\cline{2-7}
& F1 & NMI & JAC & F1 & NMI & JAC \\ 
\hline
\textbf{Cora}      & 38.45 & 30.56 & 22.14 & 47.12 & 32.41 & 28.45 \\
\textbf{Flickr}    & 27.12 & 18.24 & 17.54 & 31.56 & 27.95 & 20.88 \\
\textbf{CiteSeer}  & 29.24 & 20.55 & 17.85 & 36.21 & 29.13 & 21.89 \\
\textbf{Marvel}    & 34.12 & 20.88 & 18.15 & 40.88 & 28.91 & 23.85 \\
\textbf{Google}    & 38.56 & 23.12 & 25.41 & 44.65 & 31.88 & 33.12 \\
\textbf{MovieLens} & 22.15 & 14.55 & 12.48 & 28.34 & 24.12 & 16.65 \\
\hline
\textbf{Average} $+/-$ & - & - & - & +6.51 & +7.75 & +5.21 \\
\hline
\rule{0pt}{10pt}
\multirow{2}{*}{\textbf{Dataset}} & \multicolumn{3}{c|}{\textbf{SAH-Ncut + OrigBip}} & \multicolumn{3}{c}{\textbf{SAH-Ncut + OrigBip + Rep.}} \\
\cline{2-7}
& F1 & NMI & JAC & F1 & NMI & JAC \\ 
\hline
\textbf{Cora}      & 50.25 & 34.58 & 33.51 & 53.18 & 36.19 & 35.29 \\
\textbf{Flickr}    & 34.85 & 29.08 & 24.21 & 35.29 & 30.12 & 25.49 \\
\textbf{CiteSeer}  & 39.17 & 34.41 & 24.10 & 41.97 & 35.18 & 25.47 \\
\textbf{Marvel}    & 42.02 & 31.20 & 26.91 & 43.91 & 36.51 & 27.49 \\
\textbf{Google}    & 49.28 & 36.21 & 33.65 & 51.09 & 40.38 & 34.38 \\
\textbf{MovieLens} & 30.15 & 25.89 & 18.12 & 32.01 & 28.14 & 18.29 \\
\hline
\textbf{Average} $+/-$ & +9.34 & +9.75 & +7.82 & +11.30 & +13.11 & +8.81 \\
\hline
\end{tabular}}
\caption{Comparison with Traditional Ncut. + Rep. denotes adding offline representation learning.}
\label{table:Ncut}
\end{table}

\begin{figure}
    \centering
    \includegraphics[width=1\linewidth]{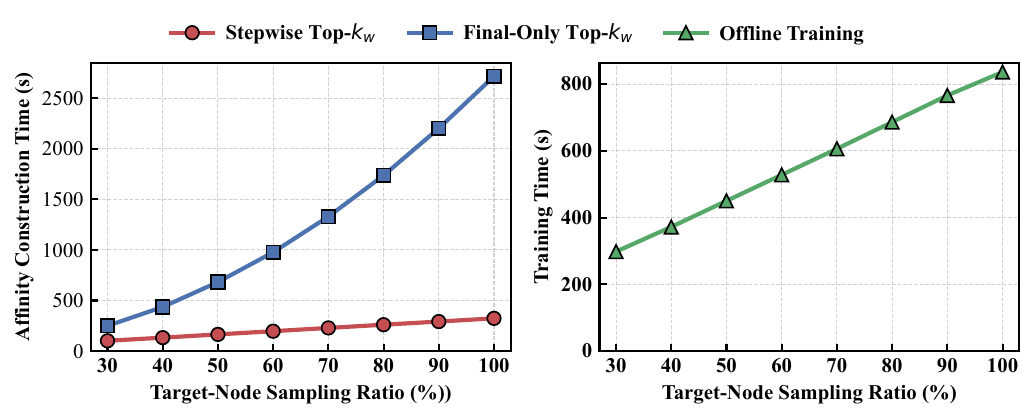}
    \caption{Scalability testing (Best viewed in color).}
    \label{fig:scalability}
\end{figure}

\subsection{Comparison with Traditional Ncut}
Table~\ref{table:Ncut} reports a progressive comparison in which Traditional
Ncut~\cite{lin2025ncsac} is first replaced by SAH-Ncut, the
original-bipartite cut objective (i.e., OrigBip) is then added, and offline
representation learning is finally enabled. Traditional Ncut denotes the
normalized cut evaluated on the original bipartite incidence structure alone,
without attribute information or higher-order affinity. All variants share the
same online search procedure and community-size budget, so the differences
isolate the offline objective. Relative gain is computed per metric from the
dataset-averaged scores and then averaged over the three metrics.
(1) Traditional Ncut vs. SAH-Ncut. Replacing the cut objective improves all
three metrics on all six datasets, with an average relative gain of 28.17\%.
The margin is widest on NMI, which is the metric that responds to how
membership mass is distributed rather than to the size of the retrieved set,
suggesting that cut quality measured on the structure-attribute higher-order
affinity graph is a closer proxy for community-level agreement than cut quality
measured on the incidence structure alone.
(2) SAH-Ncut vs. SAH-Ncut + OrigBip. Adding OrigBip raises the relative gain to
40.17\%. The two objectives constrain boundaries at different levels: SAH-Ncut
acts on affinities that already aggregate multi-step structural and
attribute-induced transitions, whereas OrigBip is evaluated directly on
bipartite incidence pairs. Keeping an explicit penalty on the original
incidence view therefore prevents the assignment from being driven entirely by
the smoothed affinity graph, and the two terms are complementary rather than
redundant. The gain concentrates on NMI and JAC, both of which reward correctly
excluding non-members, and the largest single-dataset improvements appear on
CiteSeer and Google.
(3) SAH-Ncut + OrigBip vs. SAH-Ncut + OrigBip + Rep. Learning the
representations offline lifts the relative gain to 47.92\%. This increment is
smaller than either objective-level increment, which is consistent with the
division of labour in our design: the two cut objectives determine what
constitutes a well-separated latent group, while the representations determine
how accurately candidates can be scored against it during expansion.
Across the six datasets and three metrics, every entry increases monotonically
along the three variants, so the ordering does not depend on which dataset or
metric is used to read the table.

\subsection{Hyperparameter Analysis}
Figure~\ref{fig:parameter_sensitivity} examines the sensitivity
of F1-score to the original-incidence weight \(\lambda_b\) and
orthogonality weight \(\lambda_0\), varied from \(0.1\) to
\(1.0\) with all other settings fixed. Across six datasets,
strong performance generally occupies a broad intermediate
region rather than an isolated parameter combination, although
Flickr and Marvel exhibit greater local variation than the
other datasets. This behavior is consistent with the roles of
the two terms: a moderate \(\lambda_b\) incorporates original
bipartite structural cohesiveness without overwhelming the
higher-order affinity objective, while a moderate
\(\lambda_0\) discourages overlapping or collapsed assignments
without excessively restricting representation learning.
Performance often decreases toward extreme weight
combinations, and the precise optimum varies across datasets.
The broad high-performing regions indicate that the offline
dual-view objective achieves a stable balance between
higher-order affinity compactness, original-incidence
cohesiveness, and assignment regularity without relying on
fragile hyperparameter tuning.  
Figure~\ref{fig:T} reports F1-score and NMI of
\ourname\ on six datasets as the number of random-walk steps \(T\)
varies from 2 to 8. Each result is averaged over five independent
runs. All six datasets achieve peak F1-score and NMI at
\(T=4\). Increasing \(T\) from 2 to 4 generally improves performance,
indicating that very short walks cannot sufficiently capture
informative higher-order dependencies. Further increasing \(T\)
provides no consistent improvement and causes noticeable performance
degradation on several datasets, particularly Flickr, Google, and
Marvel. This suggests that excessively long walks may incorporate
weakly related nodes and dilute useful structural and attribute
information. Overall, \(T=4\) provides an effective balance between
capturing higher-order dependencies and preserving informative
signals.

\subsection{Scalability Testing}

\begin{table}[t]
\centering
\footnotesize
\setlength{\tabcolsep}{2.3pt}
\renewcommand{\arraystretch}{1.05}

\begin{tabular*}{\columnwidth}{
    @{\extracolsep{\fill}}
    lcccc
    @{}
}
\toprule
\textbf{Variant}
&
\makecell{\textbf{Time} \(\downarrow\)}
&
\makecell{\textbf{F1} \(\uparrow\)}
&
\makecell{\textbf{NMI} \(\uparrow\)}
&
\makecell{\textbf{JAC} \(\uparrow\)}
\\
\midrule

Stepwise Top-\(k_w\)
& \textbf{323.5}
& 51.77
& 48.38
& 34.52
\\

Final-Only Top-\(k_w\)
& 2715.8
& \textbf{52.89}
& \textbf{48.51}
& \textbf{36.77}
\\

\bottomrule
\end{tabular*}

\caption{Comparison of truncation schedules on the complete Google
dataset.}
\label{tab:truncation_comparison}
\end{table}

\begin{figure*}[t]
    \centering

    \captionsetup[subfigure]{
        font=footnotesize,
        labelformat=parens,
        labelsep=space,
        justification=centering,
        skip=1pt
    }

    \subcaptionbox{Ground-truth (U)\label{fig:case_a}}[0.192\textwidth]{%
        \includegraphics[
            width=0.192\textwidth,
            trim=0 8 0 8,
            clip
        ]{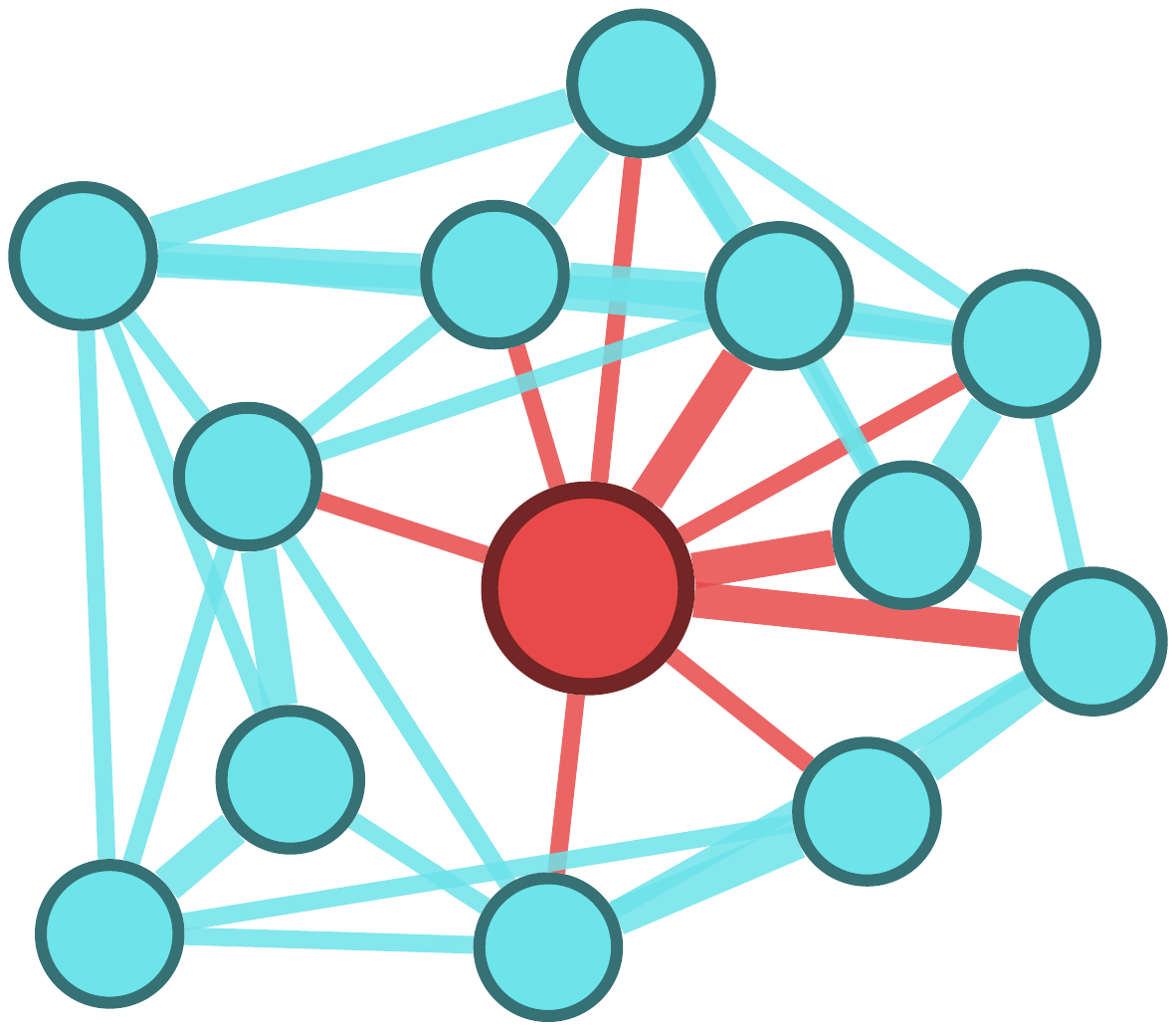}%
    }\hfill%
    \subcaptionbox{TOP-r (U)\label{fig:case_b}}[0.192\textwidth]{%
        \includegraphics[
            width=0.192\textwidth,
            trim=0 8 0 8,
            clip
        ]{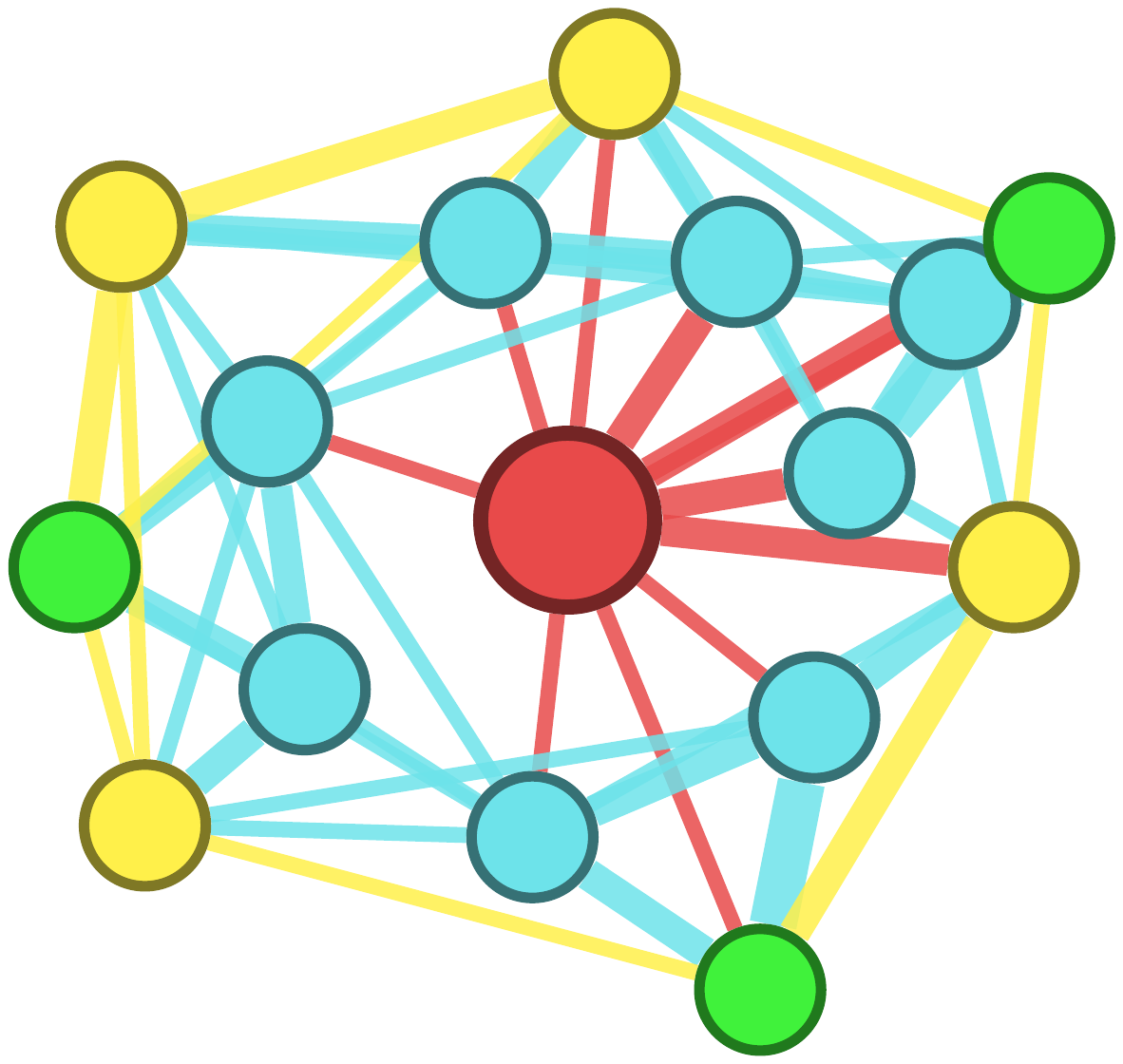}%
    }\hfill%
    \subcaptionbox{CommunityDF (U)\label{fig:case_c}}[0.192\textwidth]{%
        \includegraphics[
            width=0.192\textwidth,
            trim=0 8 0 8,
            clip
        ]{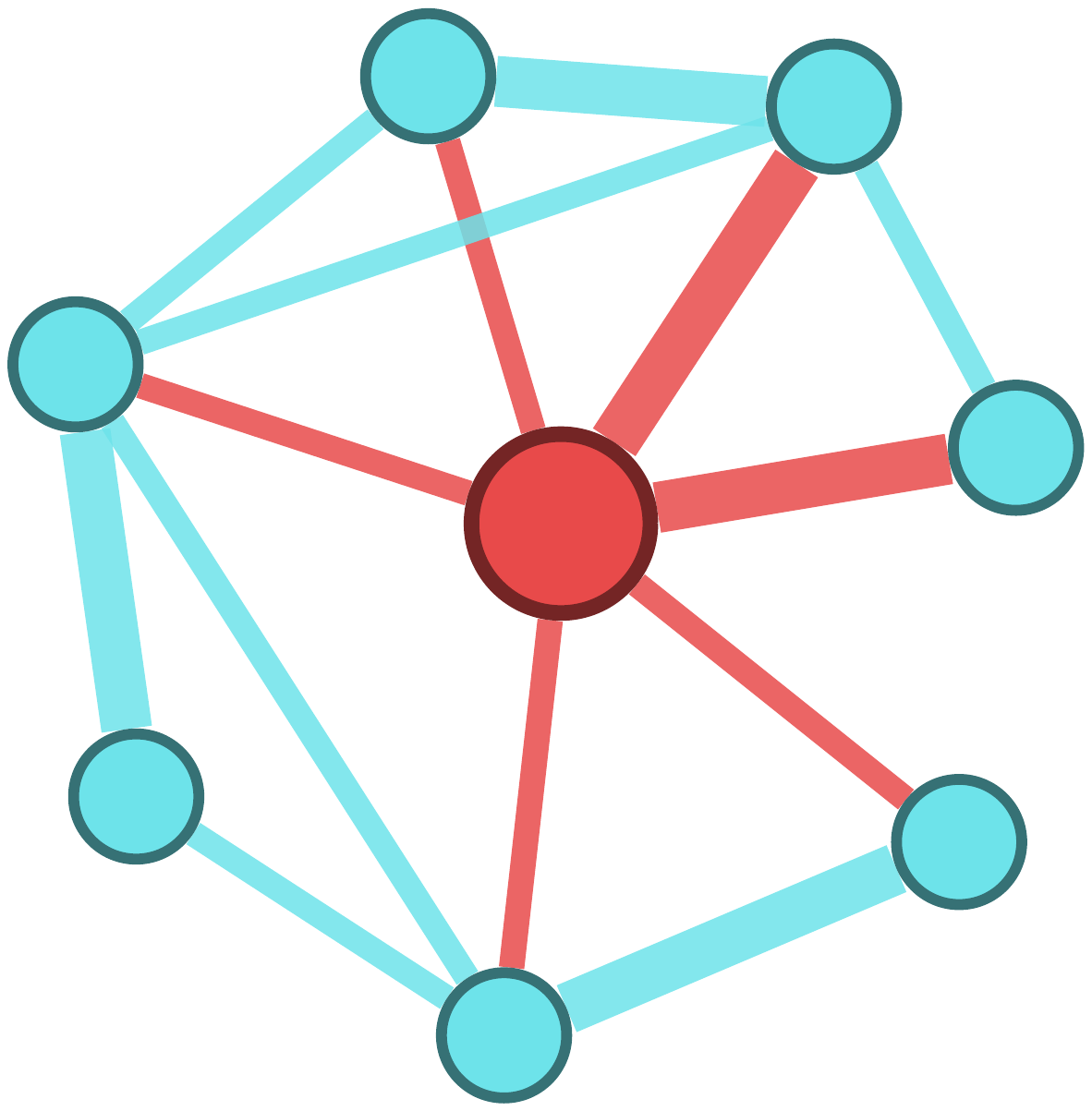}%
    }\hfill%
    \subcaptionbox{HOPE+ (U)\label{fig:case_d}}[0.192\textwidth]{%
        \includegraphics[
            width=0.192\textwidth,
            trim=0 8 0 8,
            clip
        ]{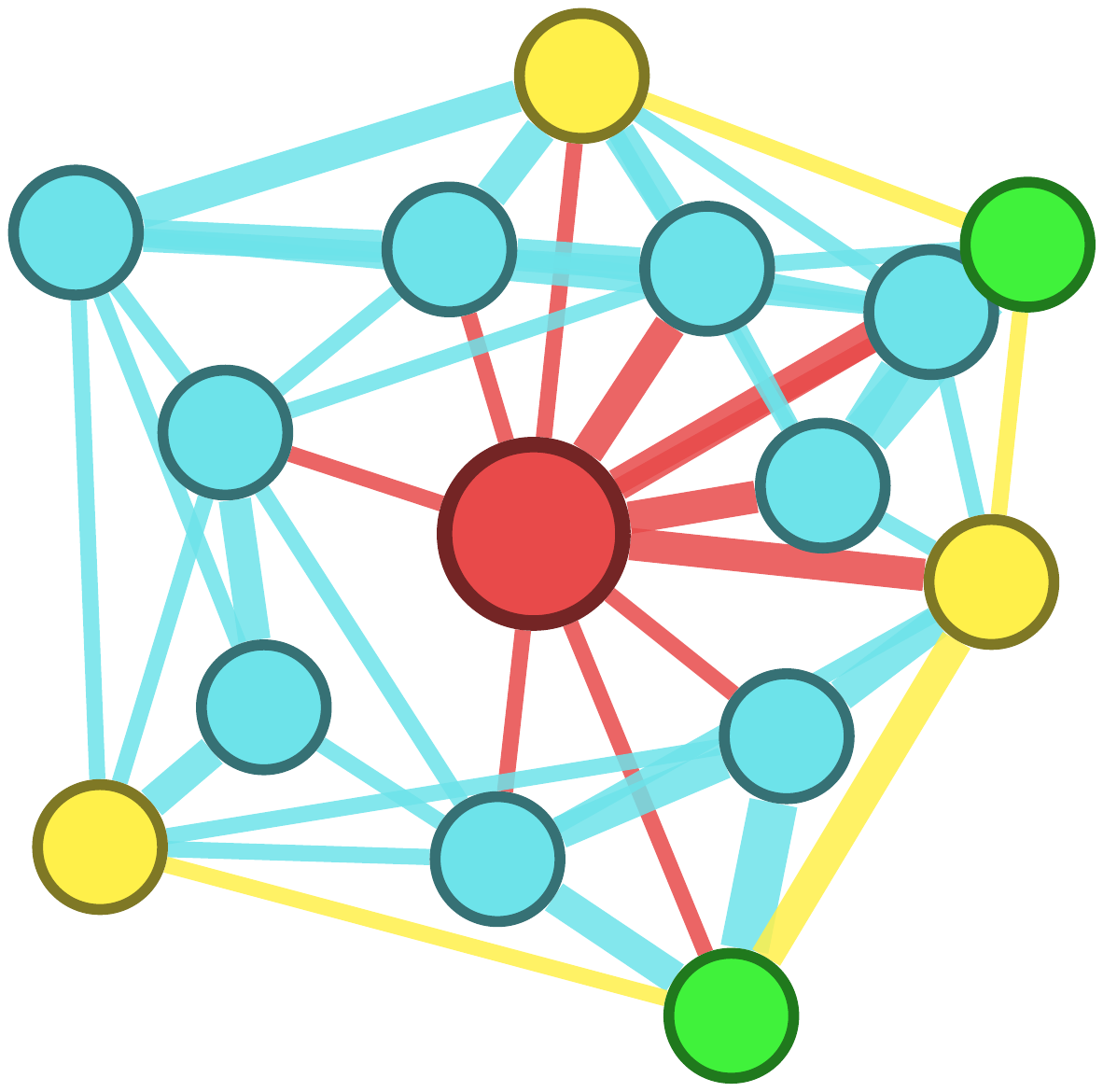}%
    }\hfill%
    \subcaptionbox{\ourname\ (U)\label{fig:case_e}}[0.192\textwidth]{%
        \includegraphics[
            width=0.192\textwidth,
            trim=0 8 0 8,
            clip
        ]{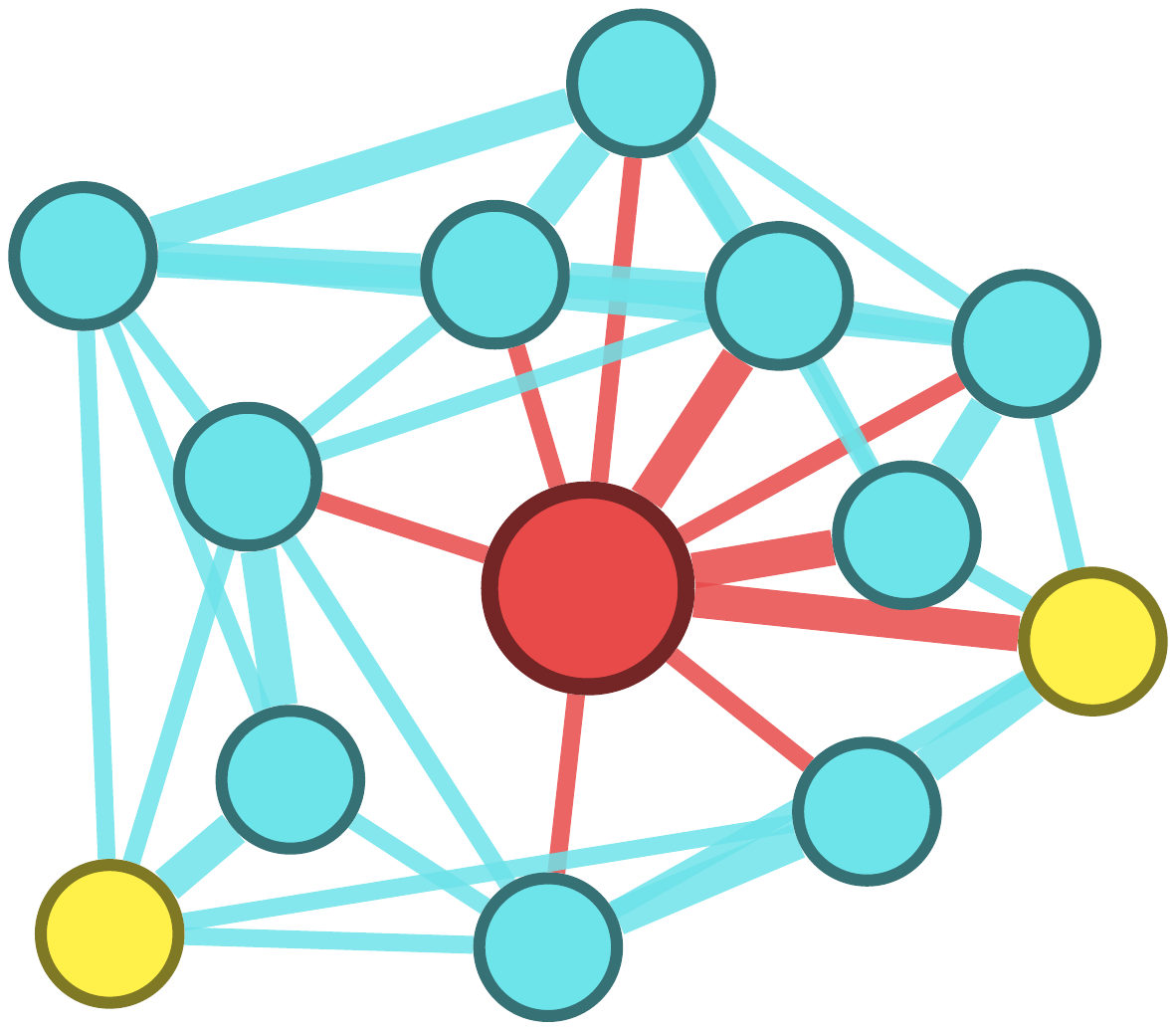}%
    }\par

    \medskip

    \subcaptionbox{Ground-truth (V)\label{fig:case_f}}[0.192\textwidth]{%
        \includegraphics[
            width=0.192\textwidth,
            trim=0 8 0 8,
            clip
        ]{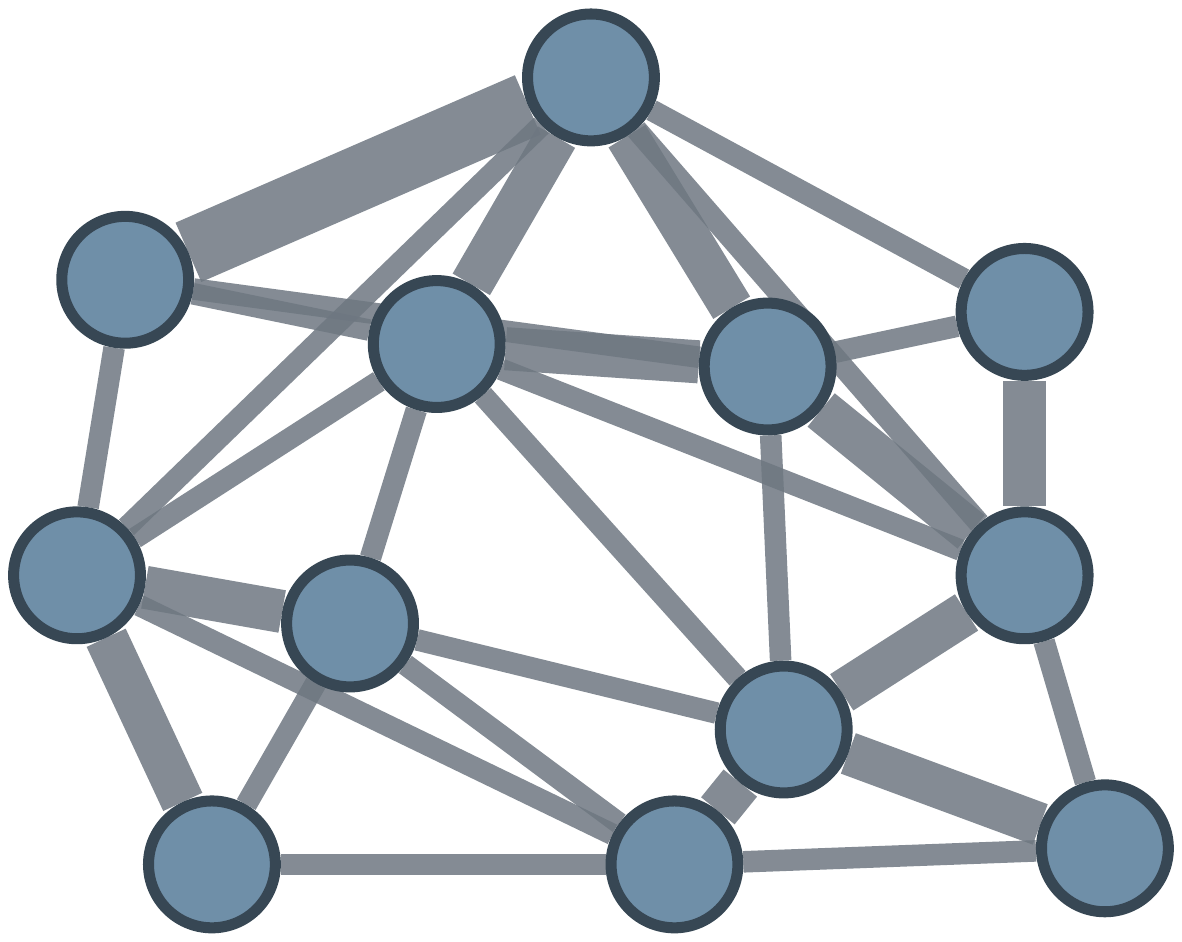}%
    }\hfill%
    \subcaptionbox{TOP-r (V)\label{fig:case_g}}[0.192\textwidth]{%
        \includegraphics[
            width=0.192\textwidth,
            trim=0 8 0 8,
            clip
        ]{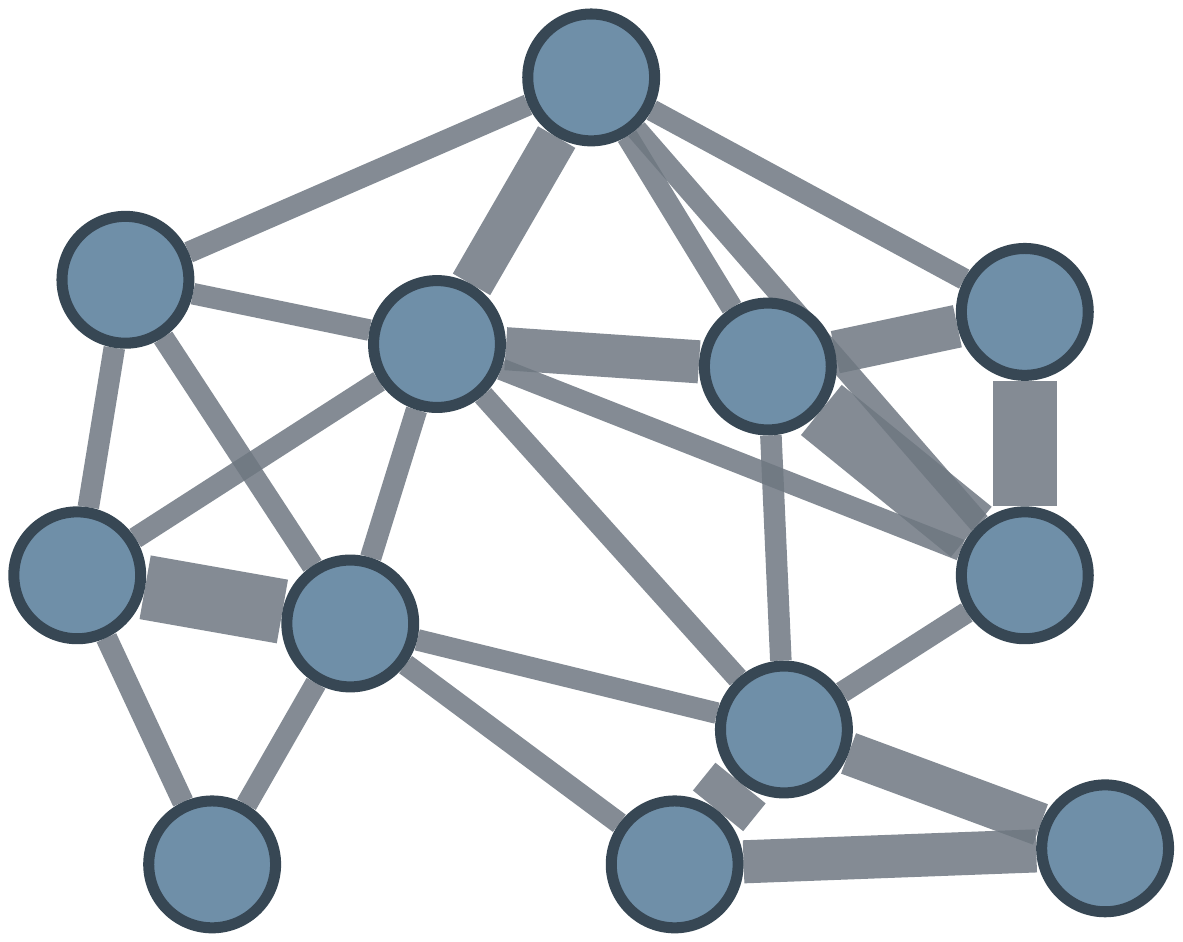}%
    }\hfill%
    \subcaptionbox{CommunityDF (V)\label{fig:case_h}}[0.192\textwidth]{%
        \includegraphics[
            width=0.192\textwidth,
            trim=0 8 0 8,
            clip
        ]{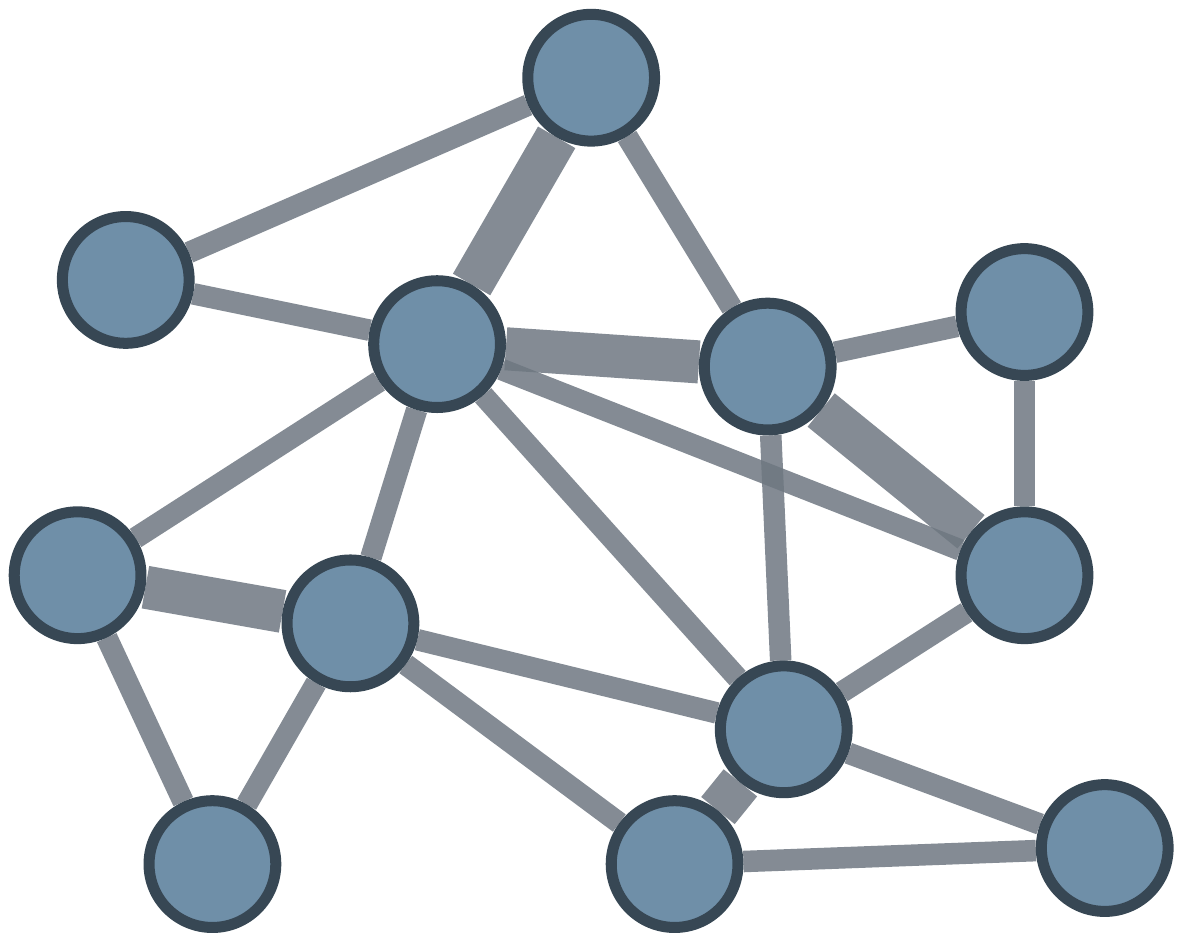}%
    }\hfill%
    \subcaptionbox{HOPE+ (V)\label{fig:case_i}}[0.192\textwidth]{%
        \includegraphics[
            width=0.192\textwidth,
            trim=0 8 0 8,
            clip
        ]{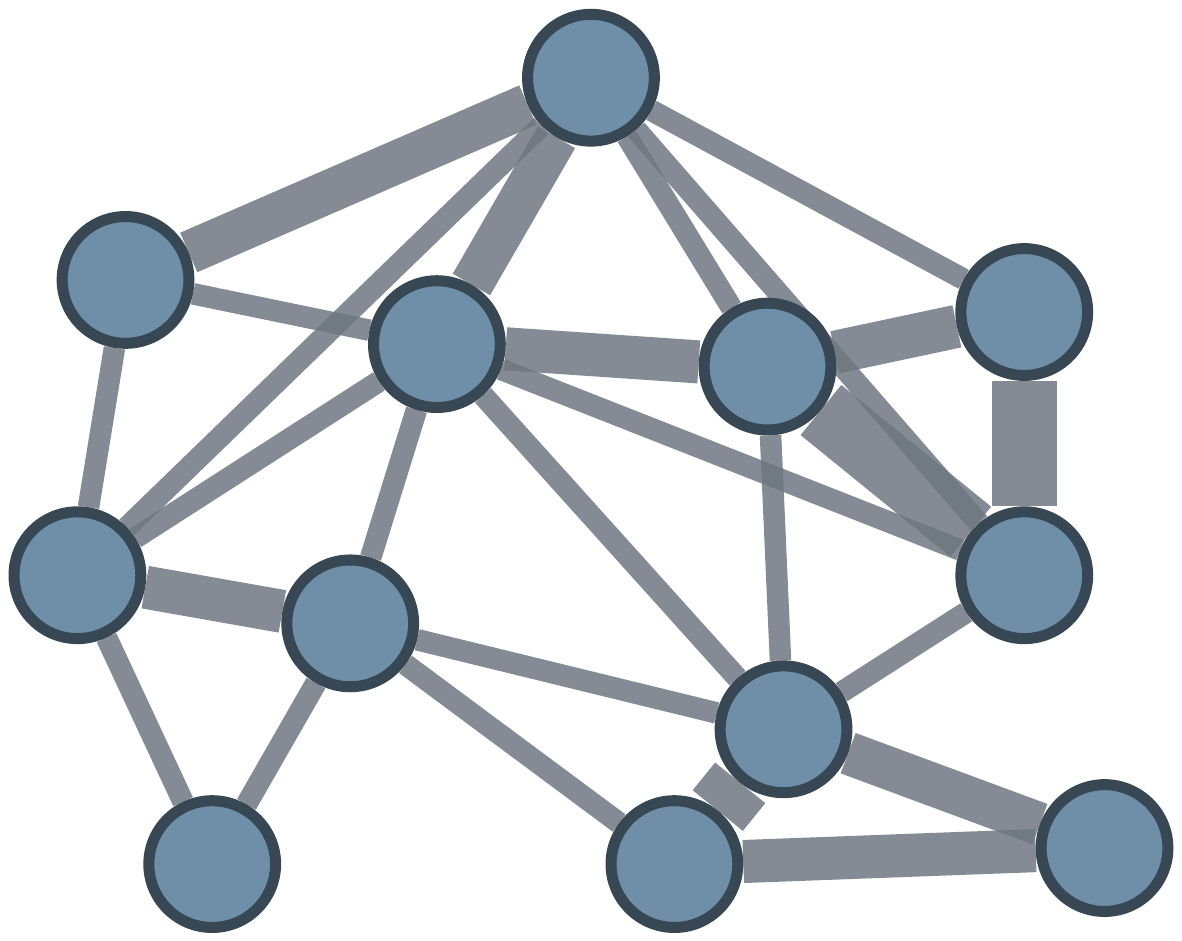}%
    }\hfill%
    \subcaptionbox{\ourname\ (V)\label{fig:case_j}}[0.192\textwidth]{%
        \includegraphics[
            width=0.192\textwidth,
            trim=0 8 0 8,
            clip
        ]{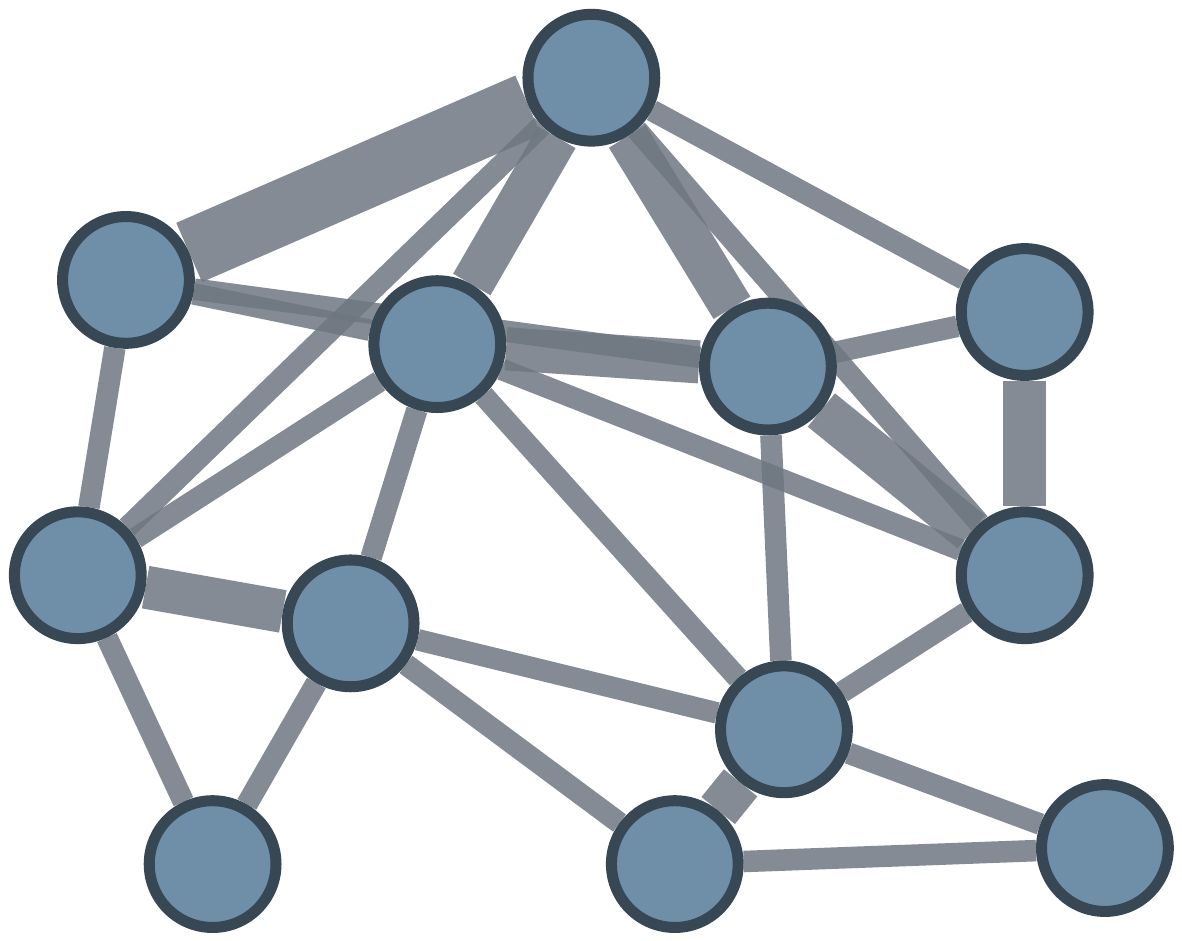}%
    }\par

    \caption{Case study. All methods use the same community-size
    budget. Red denotes the query node, blue denotes correctly
    retrieved ground-truth nodes, yellow denotes false negatives,
    and green denotes false positives. Node positions are fixed
    across methods for direct comparison.}
    \label{fig:case_study_grid}
\end{figure*}

Figure~\ref{fig:scalability} evaluates scalability on the Google graph by varying the
target-node sampling ratio from \(30\%\) to \(100\%\). At each
ratio, both variants use the same sampled graph and otherwise
identical settings, with offline training fixed to \(150\)
epochs. Each configuration is repeated five times under the
same experimental settings, and the mean result is reported.
Stepwise Top-\(k_w\) truncates each row after every restart-
propagation update, whereas Final-Only Top-\(k_w\) applies
truncation only after the final update. (1) Stepwise Top-\(k_w\) exhibits approximately
proportional growth over the evaluated range, whereas
Final-Only Top-\(k_w\) grows superlinearly because intermediate
affinities are not truncated during propagation. (2) Offline
training time increases smoothly with graph scale, consistent
with representation learning over the sparse higher-order
affinity graph produced by stepwise truncation. (3) As shown in Table~\ref{tab:truncation_comparison}, on the complete
Google graph, although Stepwise Top-\(k_w\) decreases F1, NMI,
and JAC by \(1.12\), \(0.13\), and \(2.25\) percentage points,
respectively, it reduces affinity-graph construction time from
\(2715.8\) to \(323.5\) seconds, delivering an
\(8.40\times\) speedup. Therefore, stepwise sparsification
substantially improves construction efficiency at the cost of
a modest and quantifiable reduction in community quality.

\subsection{Additional Ablation Studies}

Figure~\ref{fig:fig:ablation_supp} presents the ablation results for the two
remaining components of \ourname\ that are not covered by the ablation
reported in the main text, namely the orthogonality regularizer applied
during offline training and the structural screen applied during online
expansion. Specifically, w/o $\mathcal{L}_{\mathrm{orth}}$ trains the
encoder with $\lambda_0=0$, so that the soft assignment $S$ is shaped by
the two cut objectives alone. w/o Conductance Gate leaves the candidate
ranking unchanged but accepts the highest-ranked candidate directly.
(1) \ourname\ (i.e., Full Model) vs.\ w/o $\mathcal{L}_{\mathrm{orth}}$. Removing the orthogonality regularizer degrades performance consistently across the six datasets and the three metrics. Without this term, the soft assignment is free to concentrate its mass on a few latent groups, so that the group-wise ratios averaged by $\mathcal{L}_{\mathrm{SAH\text{-}Ncut}}$ and $\mathcal{L}_{\mathrm{OrigBip}}$ are dominated by a small number of columns of $S$. The effect also carries into the online stage, since the query-adaptive prototype and the latent-group similarity used for candidate ranking are both read from $S$.
(2) \ourname\ vs.\ w/o Conductance Gate. The candidate score combines representation similarity, local higher-order affinity, and the change in BLC, all of which express graded preferences, so a candidate can rank first while still raising $\psi_A$ substantially. The screen is the only component that rejects such a candidate outright, and its removal also eliminates one of the three termination conditions, so expansion continues until the size budget is reached or the frontier is exhausted. The resulting drop confirms that graded ranking and hard structural screening play different roles during online search.
Overall, the two components act at different stages: assignment regularity has to be maintained while the representations are learned offline, whereas structural admissibility has to be enforced when each candidate is accepted.

\subsection{Case Study}
Figure~\ref{fig:case_study_grid} presents a qualitative comparison on Cora using U-side node 128 as the query node. Under the same community-size budget, TOP-r replaces several ground-truth members with irrelevant nodes, yielding false negatives and positives, whereas CommunityDF contracts the result to a small local core, losing much of the broader ground-truth neighborhood; HOPE+ retrieves a denser region but introduces omissions and spurious members. This difference cannot be attributed to retrieving more nodes; it reflects more accurate budget allocation to ground-truth members and supporting bipartite relations.
In contrast, \ourname\ largely reconstructs the ground-truth topology around the query, incurring only two false negatives and no false positives while preserving dense internal connectivity. Importantly, all V-side structures are induced from corresponding U-side results using the same rule on the original bipartite graph; the lower row thus provides a controlled diagnostic of cross-side structural fidelity rather than an independent V-side prediction. The support structure induced by \ourname\ most closely matches the ground truth in node coverage and connectivity, while baseline-induced structures exhibit missing or redistributed support relations. This case suggests that \ourname\ improves retrieval accuracy while retaining a structurally coherent community across both sides of the bipartite graph, qualitatively complementing aggregate effectiveness results.
